\documentclass[%
 aip,
 jcp,%
 amsmath,amssymb,
 reprint,%
 floatfix,%
]{revtex4-2}

\usepackage{graphicx}
\graphicspath{{figures/}}
\usepackage{dcolumn}
\usepackage{bm}

\usepackage[utf8]{inputenc}
\usepackage[T1]{fontenc}
\usepackage{mathptmx}
\usepackage{etoolbox}
\usepackage{physics}
\usepackage{xcolor}

\newif\ifshowrev
\showrevtrue
\ifshowrev
  
\else
  
\fi

\makeatletter
\def\@email#1#2{%
 \endgroup
 \patchcmd{\titleblock@produce}
  {\frontmatter@RRAPformat}
  {\frontmatter@RRAPformat{\produce@RRAP{*#1\href{mailto:#2}{#2}}}\frontmatter@RRAPformat}
  {}{}
}%
\makeatother
\begin{document}

\title[Collective order in pusher--puller mixtures]{Non-monotonic polar order and density-fluctuation suppression in hydrodynamic pusher--puller mixtures}
\author{Z.Z. Lara-Chavero}
\author{I. Pagonabarraga}%
\affiliation{ Departament de F\'{\i}sica de la Mat\`eria Condensada, Universitat de Barcelona, Carrer de Mart\'{\i} i Franqu\'es 1, 08028 Barcelona, Spain
}%
\affiliation{Universitat de Barcelona Institute of Complex Systems (UBICS), Universitat de Barcelona, 08028 Barcelona, Spain}
 \altaffiliation[Also at ]{Universitat de Barcelona Institute of Complex Systems (UBICS), Universitat de Barcelona, 08028 Barcelona, Spain}

\author{F. Alarcón}

  \email{paco@fisica.ugto.mx}
\affiliation{%
Departamento de Ingenier\'{\i}a F\'{\i}sica, Divisi\'on de Ciencias e Ingenier\'{\i}as,
Universidad de Guanajuato, Le\'on, Mexico
}%

\date{\today}

\begin{abstract}
We use lattice-Boltzmann simulations to investigate suspensions of finite-size pusher- and puller-like squirmers in three dimensions and under quasi-two-dimensional confinement. We find that the steady-state global polar order depends non-monotonically on the pusher fraction. At intermediate dipolar activity, mixtures can display stronger polar order than either corresponding pure suspension. This enhancement is not captured only by the mean active stress, which vanishes at the equimolar composition for the symmetric mixtures considered here. The species-resolved order further reveals an orientational asymmetry, with pushers more strongly ordered than pullers over part of the mixed regime. In contrast to the non-monotonic composition dependence of polar order, the number-fluctuation exponent is largest in puller-rich suspensions and decreases as pushers are added. Since polar order and density fluctuations become partially decoupled, the most strongly ordered mixtures are   not the most density-heterogeneous ones. This contrast is observed in both three-dimensional and quasi-two-dimensional geometries, while the composition range supporting enhanced order narrows as the packing fraction increases. Our results show that hydrodynamic interactions in finite-size pusher--puller mixtures generate a non-monotonic dependence of collective polar order on composition that cannot be explained solely by cancellation of the mean active stress. We discuss a possible role of the suppression of puller-rich density aggregates. A direct microscopic test of this mechanism remains an open task.
\end{abstract}

\maketitle

\section{\label{sec:intro}Introduction}

Active suspensions are intrinsically out-of-equilibrium fluids in which self-propulsion and interactions generate collective motion, clustering, and large-scale fluctuations~\cite{bechinger2016active,vicsek2012collective,elgeti2015physics}. For microswimmers operating at low Reynolds number, the flow generated by an individual swimmer is an important mediator of these collective dynamics. At leading order, the far-field flow of a force- and torque-free swimmer is characterized by a force dipole (stresslet), whose sign distinguishes extensile pushers from contractile pullers~\cite{pedley2016spherical,Lighthill1952,Blake1971,Ishikawa2006,Evans11}. The sign and magnitude of this dipole influence orientational correlations, density organization, and the stability of collective states.

The collective dynamics of monodisperse squirmer suspensions have been studied extensively. Depending on the dipolar strength and concentration, puller suspensions can develop polar order and dense structures, whereas sufficiently strong pusher activity can promote strongly fluctuating and vortical states~\cite{alarcon2013spontaneous,pagonabarraga2013structure,Thampi2016,Giomi2015}. These findings establish that the hydrodynamic signature of a swimmer is a key control on collective behavior. They do not, however, determine what happens when swimmers with opposite stresslet signs coexist and interact through the same fluid.

This question is not answered by simply averaging the stresslets. In the symmetric mixtures considered here, pushers and pullers have equal and opposite values of the squirmer parameter, so the mean dipolar contribution vanishes at the equimolar composition. Such a cancellation is a statement about the average stresslet; it does not remove the finite stresslet generated by each swimmer, nor does it eliminate the near-field and many-body hydrodynamic interactions between unlike swimmers. Consequently, a mixed suspension need not behave like a suspension of neutral squirmers, and its collective state cannot in general be inferred from the mean active stress alone.

We use lattice-Boltzmann simulations of finite-size squirmers with hydrodynamic interactions resolved at the particle scale to address this issue. We vary the pusher fraction at fixed total packing fraction and compare the resulting global and species-resolved polar order with the scaling of number-density fluctuations. We find a non-monotonic composition dependence of polar order, with intermediate mixtures more strongly ordered than either pure component over a range of dipolar activities. We observe that the compositions with the strongest global polar order are not those with the strongest density heterogeneity, as    the density-fluctuation exponent is largest in puller-rich suspensions and decreases as pushers are added. 

The enhanced polar order may result either from the cancellation of the mean active stress or from finite-size, many-body hydrodynamic interactions that persist even when the average stresslet is small. We examine how this behavior changes with composition, dipolar strength, packing fraction and confinement geometry. The suppression of puller-rich aggregates offers a physical interpretation of this effect.

The remainder of the paper is organized as follows. We first describe the squirmer model, the lattice-Boltzmann method, and the observables used to characterize orientational order and number fluctuations. We then present the composition dependence of the polar order, its species-resolved contributions, and the number-fluctuation scaling in three dimensions. We finally examine quasi-two-dimensional confinement and the role of packing fraction, before discussing the implications and limitations of the results.

\section{Simulation details}
\subsection{Fluid simulation via the lattice-Boltzmann method}

We resolve the fluid-mediated interactions using a lattice-Boltzmann (LB) method. At the continuum level, the method is designed to recover the incompressible, viscous Navier--Stokes equations in the low-Mach-number regime. The LB method considers space as a lattice in which at each node the fluid behaviour is determined by the single-particle distribution function $ f_i(\bm{r},t) $, that indicates the probability of finding a fluid element in node $ \bm{r} $ at time $ t $. The LB method is based in the phase space discretization corresponding when considering that the fluid velocity in the node can only take a set of finite values, $ \{\bm{c}_i \}_{i=1}^q $, where each of this velocities link neighbour nodes and determine the lattice connectivity. In our simulations we will consider the D3Q19 model, correspondent to a 3-dimensional fluid simulation considering a set of 19 finite velocities in each node. With this considerations the fluid dynamics will emerge from the evolution in each temporal step $ \delta t $ of the single-particle evolution function:
\begin{equation}
\label{eq: f_evolution}
f_i(\bm{r}+\bm{c}_i \delta t, t + \delta t )- f_i(\bm{r}, t) = \Delta_i(\bm{r},t),
\end{equation}
where $ \Delta_i(\bm{r},t) $ is the collision term. We use a multiple-relaxation-time (MRT) collision operator~\cite{dHumieres2002,Kruger2017LBbook}. The distributions are mapped onto a set of moments, $m_a=\sum_i M_{ai} f_i$, which for the D3Q19 lattice comprise the density, the three components of the momentum density, the six independent components of the stress and nine non-hydrodynamic (ghost) moments. In moment space each moment relaxes towards its local equilibrium value $m_a^{\mathrm{eq}}$ at its own rate,
\begin{equation}
\label{eq: MRT}
\Delta_i(\bm{r},t) = -\sum_{a,b} \left(M^{-1}\right)_{ia}\,\Lambda_{ab}\left[m_b(\bm{r},t)-m_b^{\mathrm{eq}}(\bm{r},t)\right],
\end{equation}
where $\Lambda$ is a diagonal matrix of relaxation rates. The collision conserves mass and momentum. The relaxation times of the shear and bulk components of the stress are set by the shear and bulk viscosities, $\tau_s=1/2+\eta/(\rho c_s^2\,\delta t)$ and $\tau_b=1/2+\zeta/(\rho c_s^2\,\delta t)$, with $c_s=1/\sqrt{3}$ the lattice speed of sound, while all ghost moments are relaxed with unit rate, so that they are projected out at every time step~\cite{Adhikari2005}. Relaxing the ghost moments independently of the hydrodynamic ones improves numerical stability with respect to the single-relaxation-time (BGK) operator~\cite{dHumieres2002}. We work in lattice units ($\delta x=\delta t=1$, $\rho=1$) with shear and bulk viscosities $\eta=\zeta=0.8$, i.e.\ $\tau_s=\tau_b=2.9$; thermal fluctuations are not included. A general introduction to the lattice-Boltzmann method can be found in Ref.~\onlinecite{Kruger2017LBbook}.

In order to model solid particles suspended in the fluid, we introduce boundary surfaces in the lattice, distinguishing the solid nodes (inside the surface) and the fluid nodes (outside the surface), and impose a set of conditions with the goal of ensuring that the fluid velocity vanishes when in contact with the solid. During the time evolution, the component of the distribution function that would propagate into the solid node is bounced back with the opposite direction ($ \bm{c}'_i=-\bm{c}_i $) and ends up in the fluid node.

If the solid (for example a spherical particle) is moving with a local boundary velocity, then the velocity of the boundary node will be determined by the expression:
\begin{equation}\label{eq: Boundary_vel}
\bm{u}_b=\bm{u}_p + \bm{\Omega} \times (\bm{r}_b-\bm{R}_{CM}),
\end{equation}
where $ \bm{\Omega} $ is the angular velocity, $ \bm{R}_{CM} $ the centre of mass, $ \bm{r}_b $ the boundary node position and $ \bm{u}_p $ is the solid particle velocity. Momentum exchange between the fluid and the particles follows the bounce-back-on-links scheme of Ladd~\cite{Ladd1994a}. For a squirmer, the prescribed slip velocity of Eq.~\eqref{eq: squirmer_vel} is added to $\bm{u}_b$ at each boundary link~\cite{Llopis2010}.

\subsection{Squirmers}

In order to study how the microswimmers stress the fluid when moving through it, we introduce the squirmer model, a simplified model which considers the active particles as 3-dimensional colloids. Each spherical squirmer of radius $R_p$ is propelled by a prescribed tangential slip velocity at its surface, expressed in terms of the polar angle $\theta$ measured from its swimming direction:
\begin{equation} \label{eq: squirmer_vel}
\bm{u}|_{R_p} = [ B_1 \sin\theta + B_2 \sin \theta \cos \theta ] \bm{\tau},
\end{equation}
where $ \bm{\tau} $ is the unit tangent in the meridional direction and $ \theta $ is the polar angle measured from the intrinsic swimming direction $ \bm{e}_i $.

We now introduce the squirmer parameter $ \beta =B_2/B_1$ which defines the strength of the second squirming mode relative to the first one; when $ \beta <0 $ the sphere ``pushes'' itself, exerting a backwards net force on the fluid at the front and a forwards force at the back: we will refer to the squirmer as a \textit{pusher}. When $ \beta>0 $ the squirmer ``pulls'' itself through the fluid from behind: we will refer to it as a \textit{puller}. $ \beta=0 $ will correspond to a neutral squirmer \cite{pedley2016spherical}.

If we consider as our system of reference the squirmer center of mass, fluid will be moving with velocity $ v_s $. With eq. \eqref{eq: squirmer_vel} and imposing that a single squirmer particle swims force and torque free \cite{pagonabarraga2013structure}, an isolated squirmer will swim asymptotically with a speed $
v_s=\frac{2}{3}B_1 $ along its director $ \bm{e}_1 $. In all simulations $B_1=0.01$ and $B_2=\beta B_1$, so that $v_s\approx6.7\times10^{-3}$ in lattice units. With the kinematic viscosity $\nu=\eta/\rho=0.8$, the particle Reynolds number is $\mathrm{Re}=v_sR_p/\nu\approx0.02$ and the Mach number is $\mathrm{Ma}=v_s/c_s\approx0.01$, so the flow is in the Stokes regime and compressibility effects are negligible. A squirmer travels one diameter in $2R_p/v_s\approx690$ time steps.

\subsection{Interaction potential}

A repulsive potential $ U_{rep} $ is introduced because of technical issues since in our simulations particles are not allowed to overlap \cite{allen2017computer} and it is given by a soft-sphere interaction:
\begin{flushleft}
\begin{equation}\label{eq: potential_rep}
\begin{split}
&U_{rep}(r_{ij})=\\
&\left\{ \begin{array}{lcc}
\epsilon_s\Big[\Big(\dfrac{\sigma_s}{r_s}\Big)^2-\Big(\dfrac{\sigma_s}{h_0}\Big)^2\Big(1-\dfrac{2(r_s-h_0)}{h_0}\Big)\Big] &    0 < r_s \leq h_0
\\ 0 & \text{otherwise,}
\end{array}
\right.
\end{split}
\end{equation}
\end{flushleft}
where $ r_{ij} $ is the separation among the squirmers $ i $ and $ j $ and $ \epsilon_s=1.5 $ is the energy scale, $ \sigma_s = 0.5$ lattice spacings is the characteristic separation width between particles, $ \epsilon $ is the binding energy and $ r_s $ is defined as the separation radius by the expression $ r_s:=\abs{r_{ij}-\sigma} $. The parameter $ h_0 $ is introduced to ensure that the potential vanishes smoothly at $ r_s=h_0 $, and will be larger than the distance between two consecutive nodes (in our simulations $ h_0 = 1.5 $ node-to-node distance or $ h_0= 0.33 \sigma  $ in particle diameter units).

For our simulations we will employ the LBM adding the colloids boundary conditions given by the bounce-back on the links scheme. We will also consider the squirmer model boundary conditions introducing the slip velocity in eq. \eqref{eq: squirmer_vel}. Finally we will add the velocities associated to the pairwise forces given by the potential $ -\grad{U}(r_{ij}) $ from eq. \eqref{eq: potential_rep}.

In our 3D-simulations we consider the 3D squirmer particles a 3D box of dimensions $ 120 \times 120 \times 120 $ lattice spacings (so its volume $ V=120^3 $) and a particle radius $  R_p=2.3 $ lattice spacings thus being able to consider a 3D hydrodynamics. The packing fraction of squirmers is $ \phi_{3D}=0.1 $ where $ \phi_{3D}=4N \pi R_p^3 /3V$, thus the number of squirmers  $ N=3400 $. The semi-diluted suspensions of the pusher-puller mixture are made up of the fraction of overall pushers by $ \chi_A = N_A / N $, $ N_A $ of which are pushers and $ N_B = N - N_A $ are puller.

\section{\label{sec:Tools}Analysis tools}
To characterize the collective dynamics of the mixtures, we quantified the orientation order and the density fluctuations.

On the one hand, to quantify the polarity of the system, we calculate the global polar order parameter \cite{Evans11}, this parameter depends on the orientation of all the squirmers as:
\begin{equation} \label{eq:P_of_t}
P(t)=\frac{\vert\sum_{i=1}^N \hat{e}_i \vert}{N},
\end{equation}
\noindent
where $N$ is the total number of squirmers and $\hat{e}_i$ is the intrinsic direction of swimming of the $i$th-squirmer. $P(t)$ ranges from $0$ for an isotropic state with random orientations to $1$ for a perfectly aligned suspension.

To quantify the degree of orientational order in the stationary collective state we define the long-time polar order as the temporal average:
\begin{equation} \label{eq:PolarOrderInfty}
P_{\infty}=\dfrac{1}{M} {\sum_{n=1}^M P(t_n)},
\end{equation}
\noindent
where the $t_n$ are sampling times taken in the steady regime. For each species we define a separately normalized polar order parameter,
\begin{equation}
P_A(t)=\frac{1}{N_A}\left|\sum_{i\in A}\hat{\bm e}_i\right|,
\qquad
P_B(t)=\frac{1}{N_B}\left|\sum_{i\in B}\hat{\bm e}_i\right|.
\end{equation}
Their steady-state time averages are denoted by $P_{\infty A}$ and $P_{\infty B}$, and we quantify the difference between the species through
\begin{equation} \label{eq:DeltaP}
\Delta P_\infty=P_{\infty A}-P_{\infty B}.
\end{equation}
A positive value indicates that the pusher subpopulation has a larger mean polar order than the puller subpopulation. This does not necessarily mean that both species polarize in the same direction, since the comparison is based on the magnitude of their separately defined polar order parameters. 

On the other hand, the nature of emerging clusters and their intrinsic dynamics can be indirectly characterized through number density fluctuations. To this end, the simulation domain is partitioned into subregions of varying size, and for each subregion we measure the mean number of particles $\langle N \rangle$ and the standard deviation $\Delta N$. Asymptotically, these quantities obey a scaling law of the form:
\begin{equation}\label{eq:alpha}
\Delta N \sim \langle N \rangle^{\alpha}.
\end{equation}
\noindent
The exponent $\alpha$ characterizes how number fluctuations grow with the mean occupancy of a sampling region. For uncorrelated particles, $\alpha=1/2$. Values above one half indicate super-Poissonian fluctuations over the range of scales used in the fit.

\begin{figure}[htbp]
\centering
\includegraphics[width=\columnwidth]{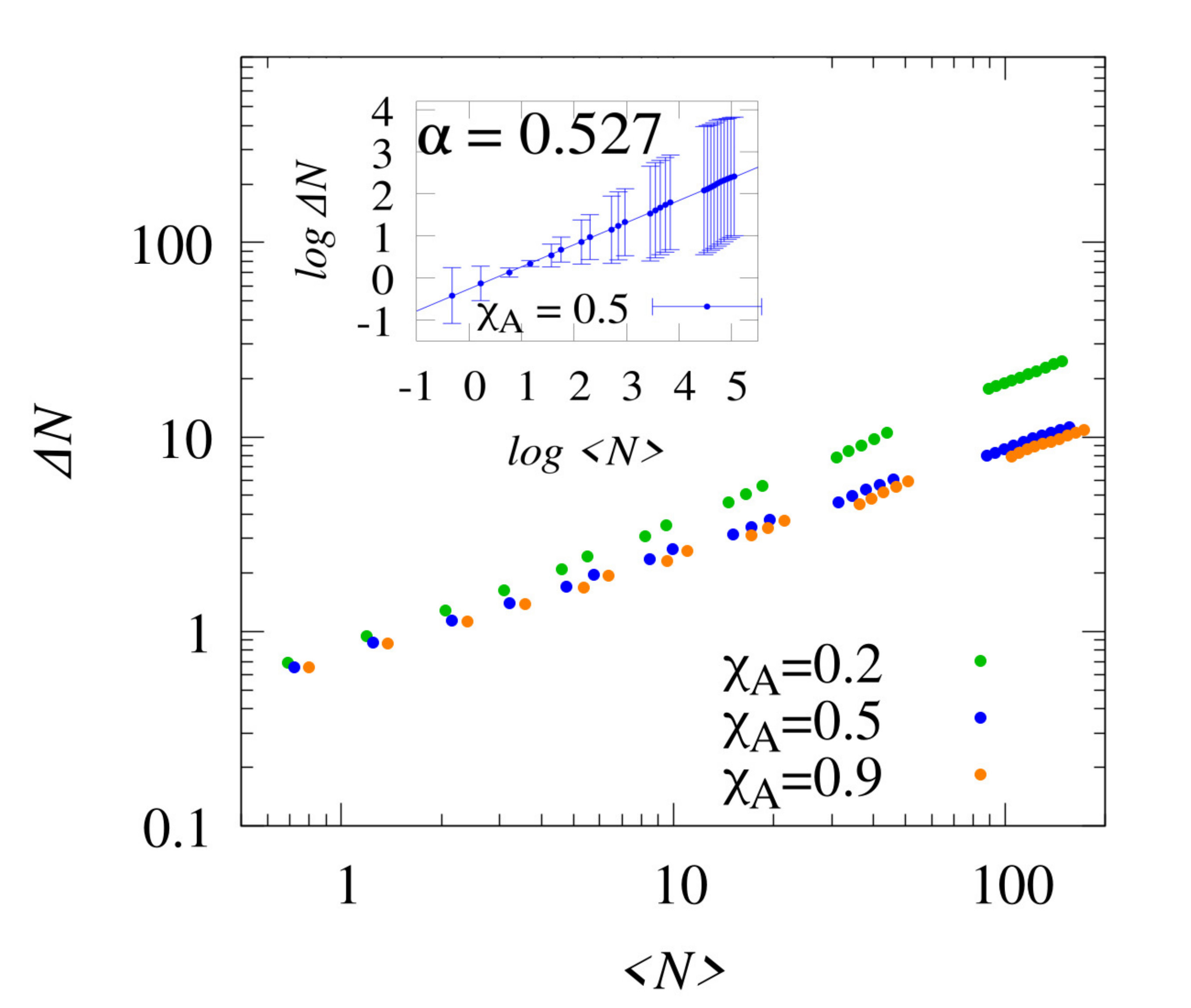}
\caption{Determination of the density fluctuation exponent $\alpha$ via the scaling relation $ \Delta N  \sim \langle N \rangle^{\alpha}$. Data correspond to a mixture with pusher fraction $\chi_A = 0.5$ and $|\beta|=0.4$ (see inset). The slope of the linear regression in log-log scale yields $\alpha = 0.527$, indicating slightly correlated fluctuations relative to the equilibrium case ($\alpha = 1/2$). Error bars represent standard deviations over multiple realizations.}
\label{fig:Alfa_reg}
\end{figure}

Figure~\ref{fig:Alfa_reg} illustrates the procedure for calculating the exponent $\alpha$ for a representative mixture with pusher fraction $\chi_A = 0.5$ and $|\beta|=0.4$. On a logarithmic scale, the data points of $\Delta N $ versus $\langle N \rangle$ collapse onto a straight line whose slope directly determines the value of $\alpha$. 

 \section{Results}

\begin{figure*}
	\centering
	\includegraphics[width=0.38\textwidth]{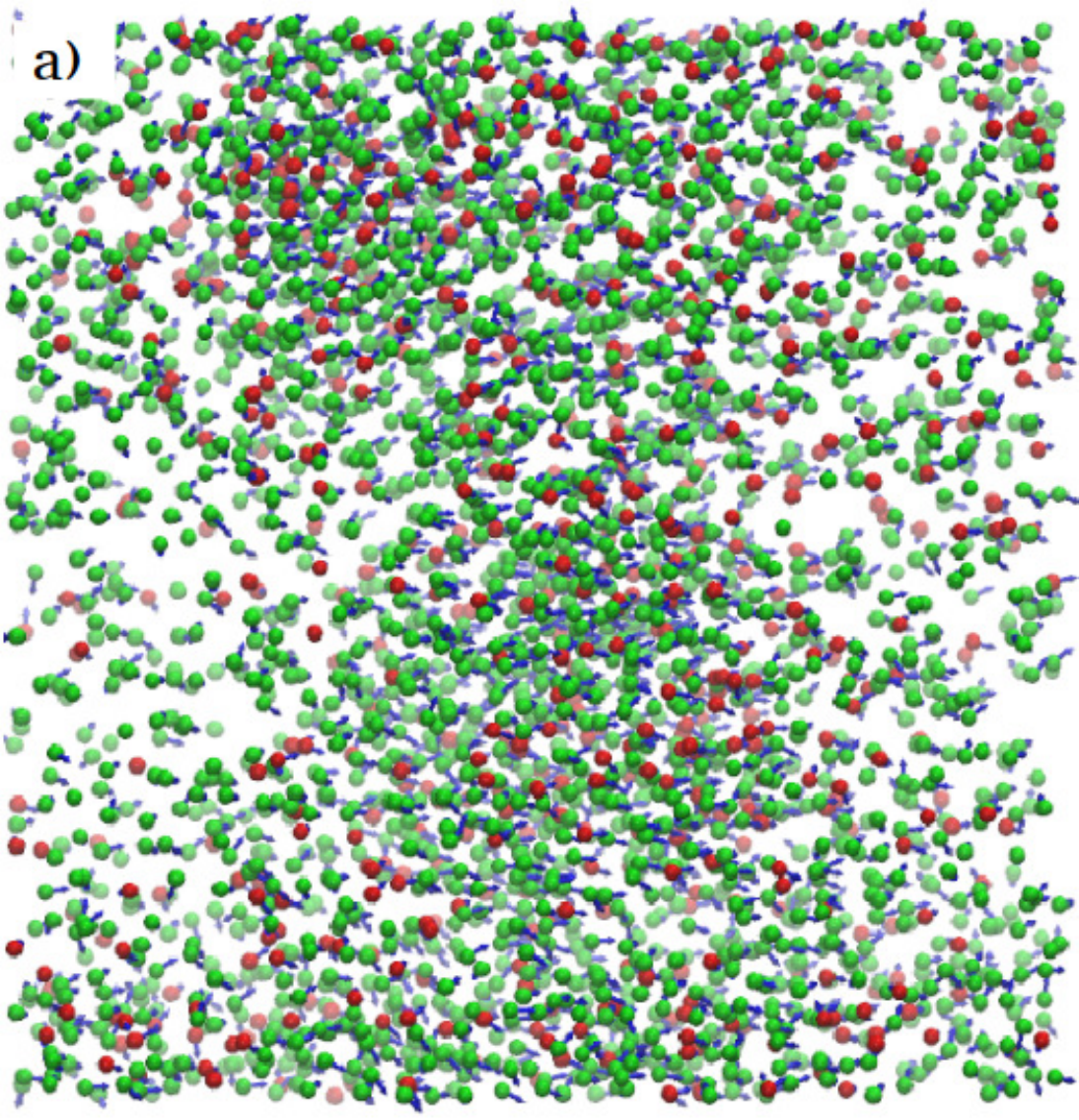}\hspace{0.05\textwidth}\includegraphics[width=0.38\textwidth]{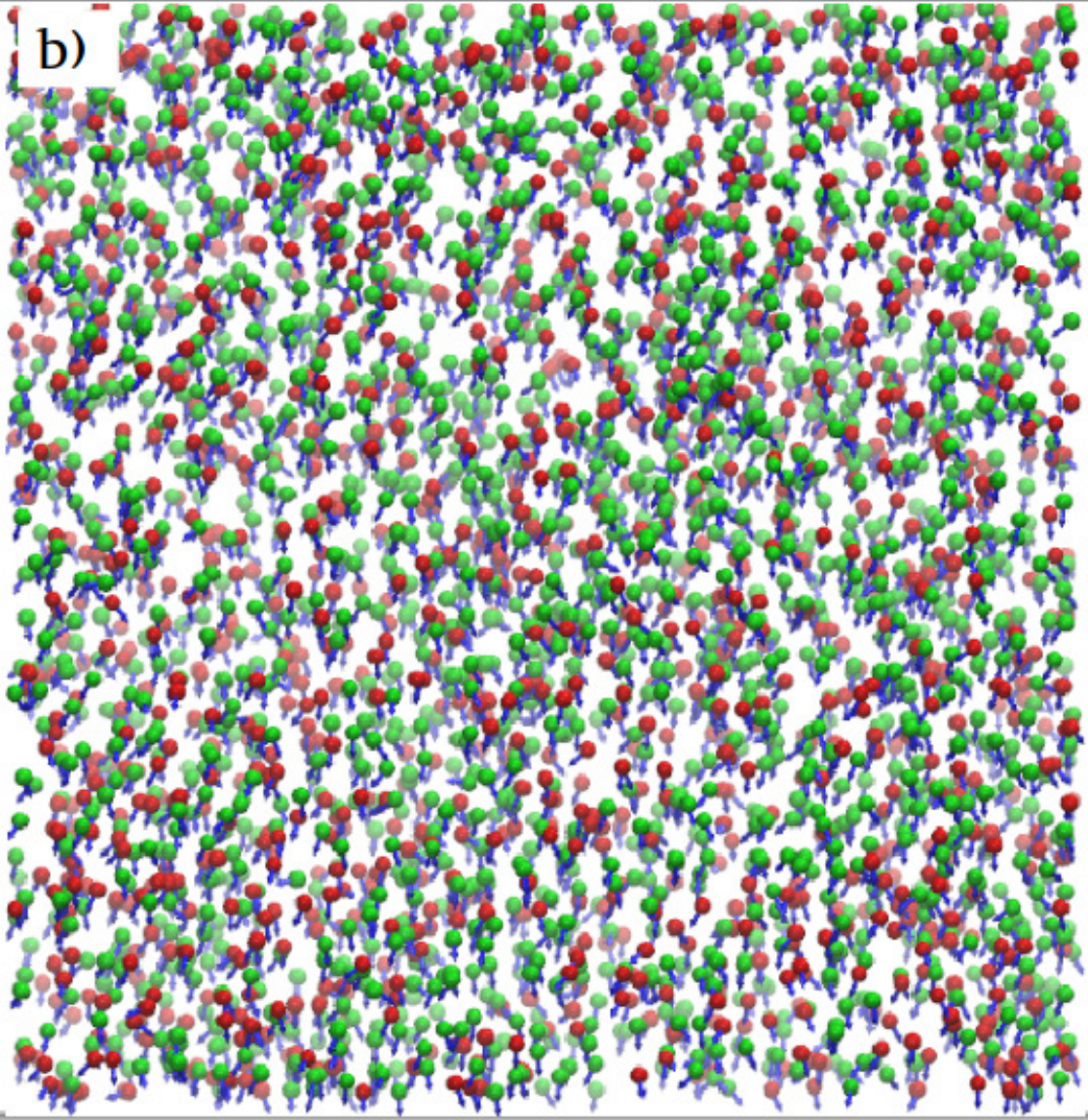}\\[10pt]
	\includegraphics[width=0.38\textwidth]{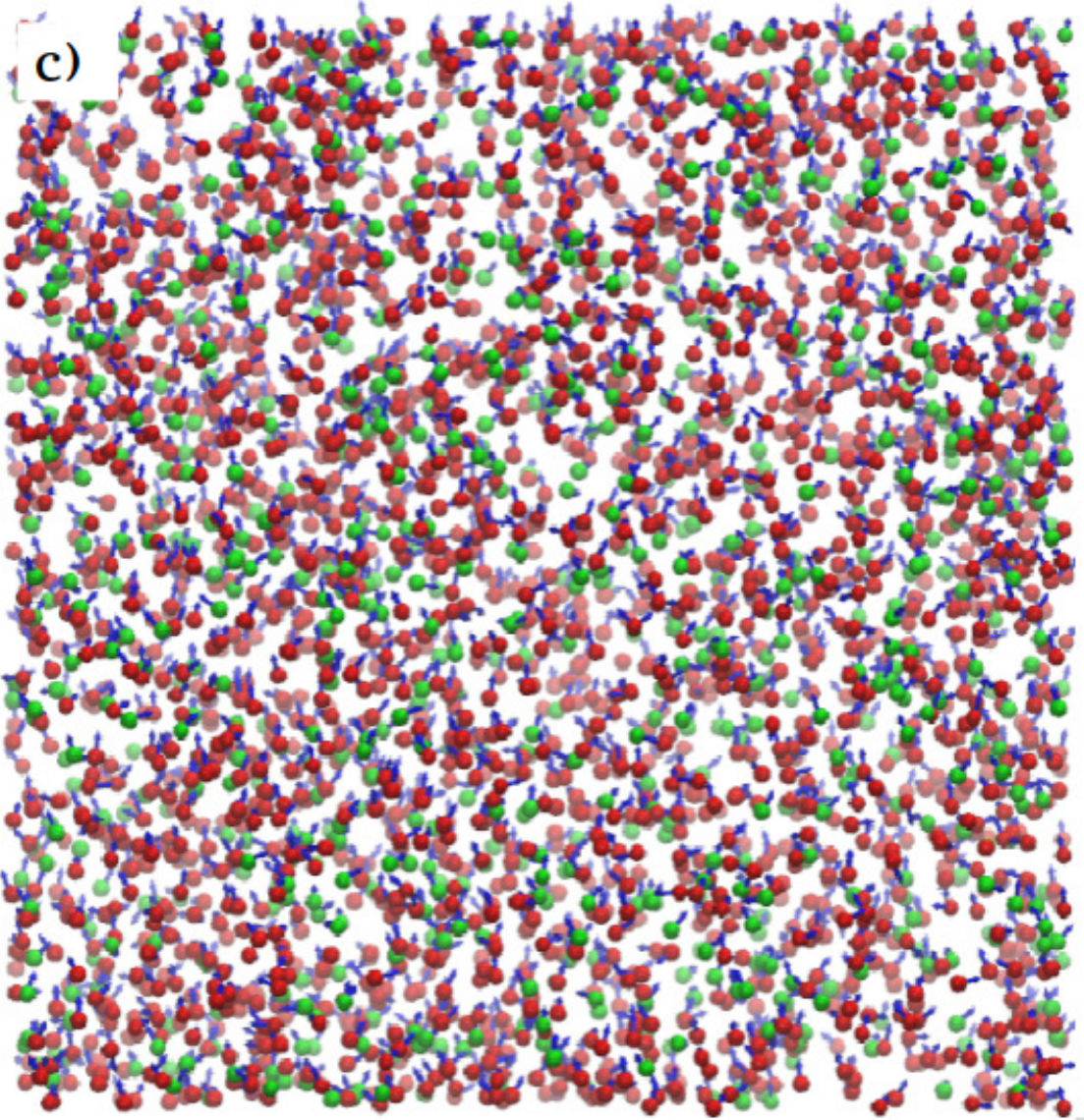}\hspace{0.05\textwidth}\includegraphics[width=0.38\textwidth]{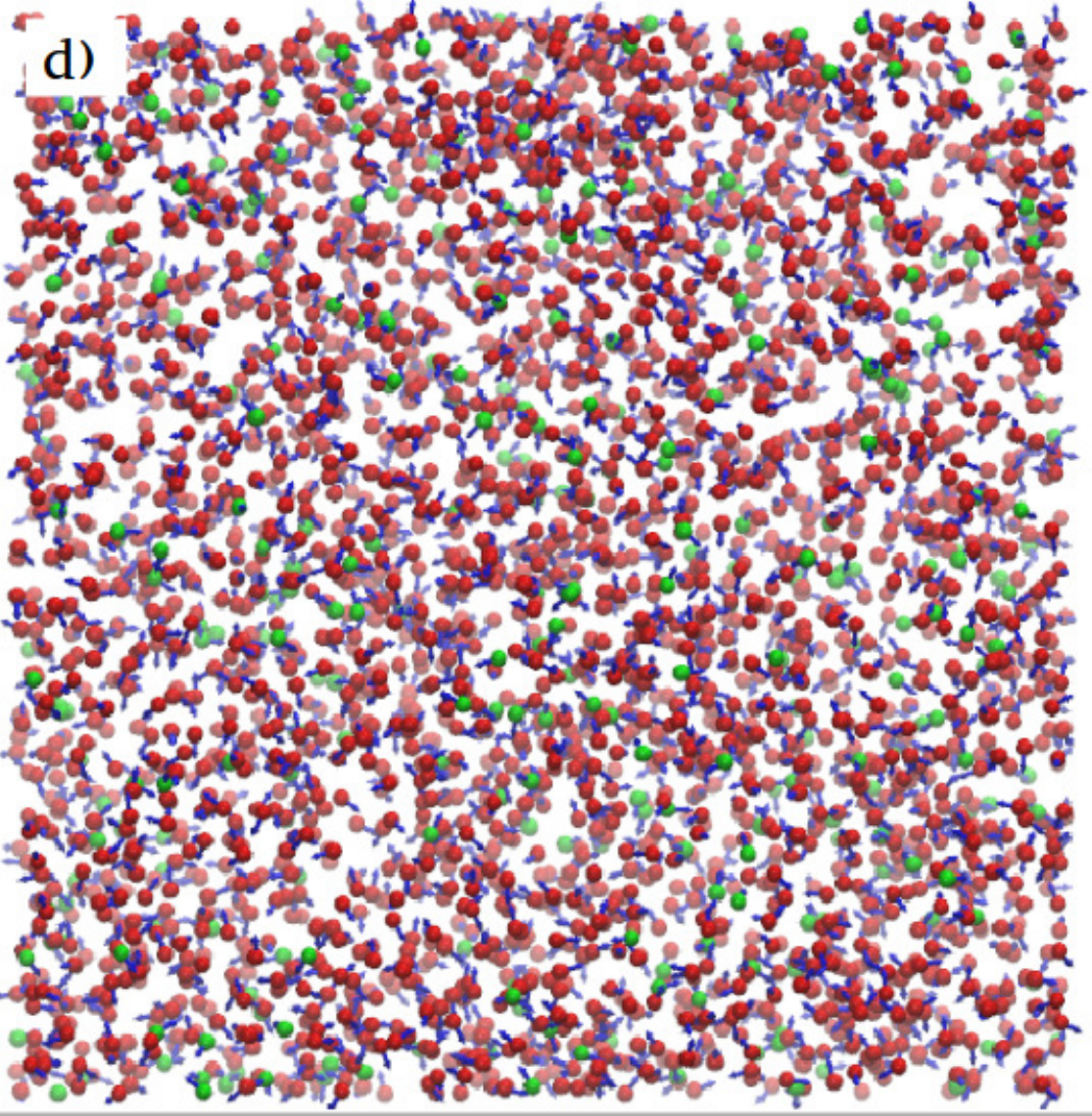}
	\caption{Simulation snapshots for different ratio of Pushers/Puller with $|\beta| = 2/5$. Pushers are depicted as red spheres, while pullers as green ones, orientation vector of all squirmers is depicted as blue arrow. a) $\chi_A=0.2$, b) $\chi_A=0.4$, c) $\chi_A=0.7$, d) $\chi_A=0.9$. Snapshots are taken in such a way that the first plane are the particles in one face of the simulation box, particles in previous planes are painted in lighter green or red \cite{VMD_cite, NMWiz_vmd}.}
	\label{fig:snapshots3D}
\end{figure*}

We first consider three-dimensional suspensions at fixed packing fraction $\phi_{3D}=0.1$ and vary the pusher fraction $\chi_A=N_A/N$. This isolates composition as the control parameter within the set of simulations reported here.

Representative configurations at $|\beta|=0.4$ are shown in Fig.~\ref{fig:snapshots3D}. The snapshots are consistent with the quantitative observation that moderate pusher fractions can coexist with substantial orientational order. They also show spatially heterogeneous configurations in some compositions. Since snapshots are individual realizations, however, they do not establish the statistics or the microscopic origin of these structures; we therefore base the comparisons below on the time-averaged observables.

\subsection{Polar order}
\begin{figure}[htbp]
    \centering
    \includegraphics[width=0.9\columnwidth]{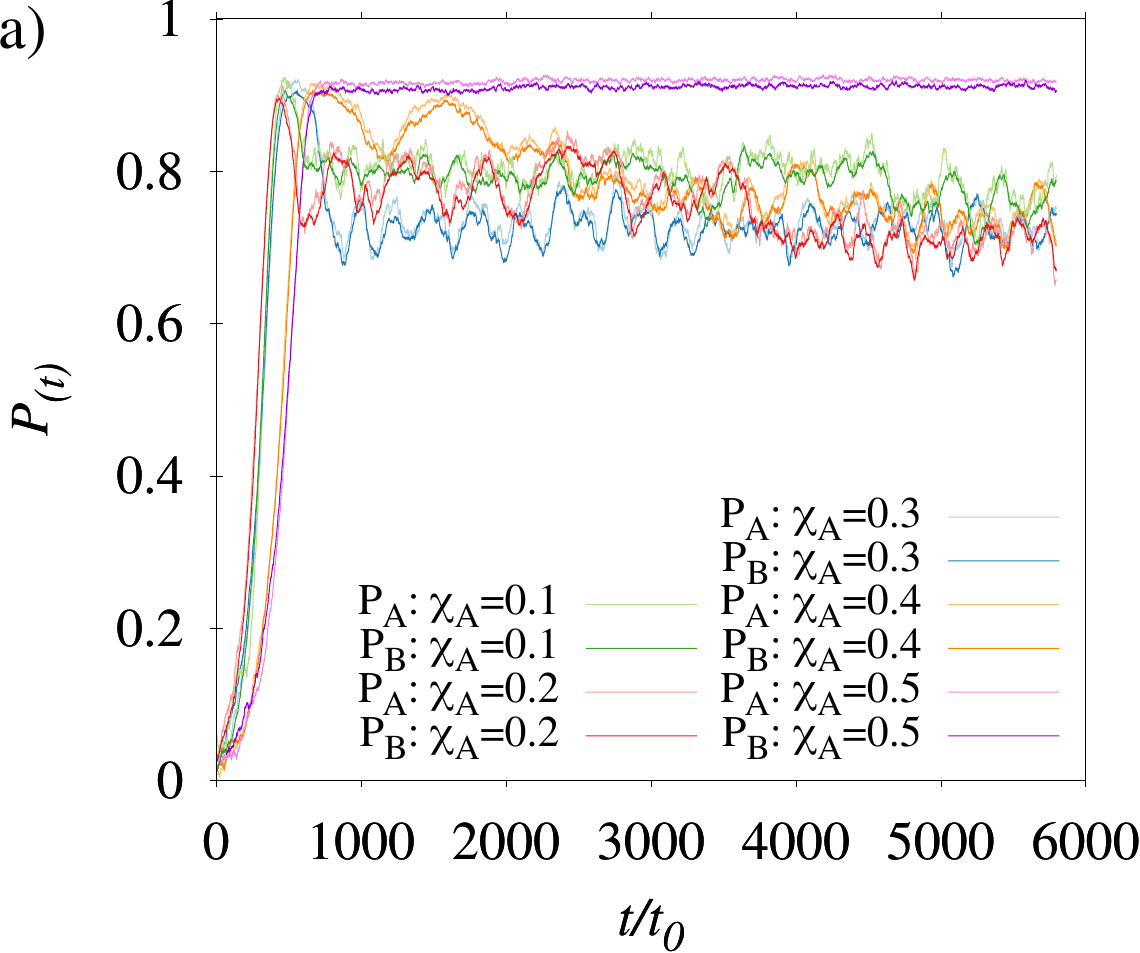}\\[4pt]
    \includegraphics[width=0.9\columnwidth]{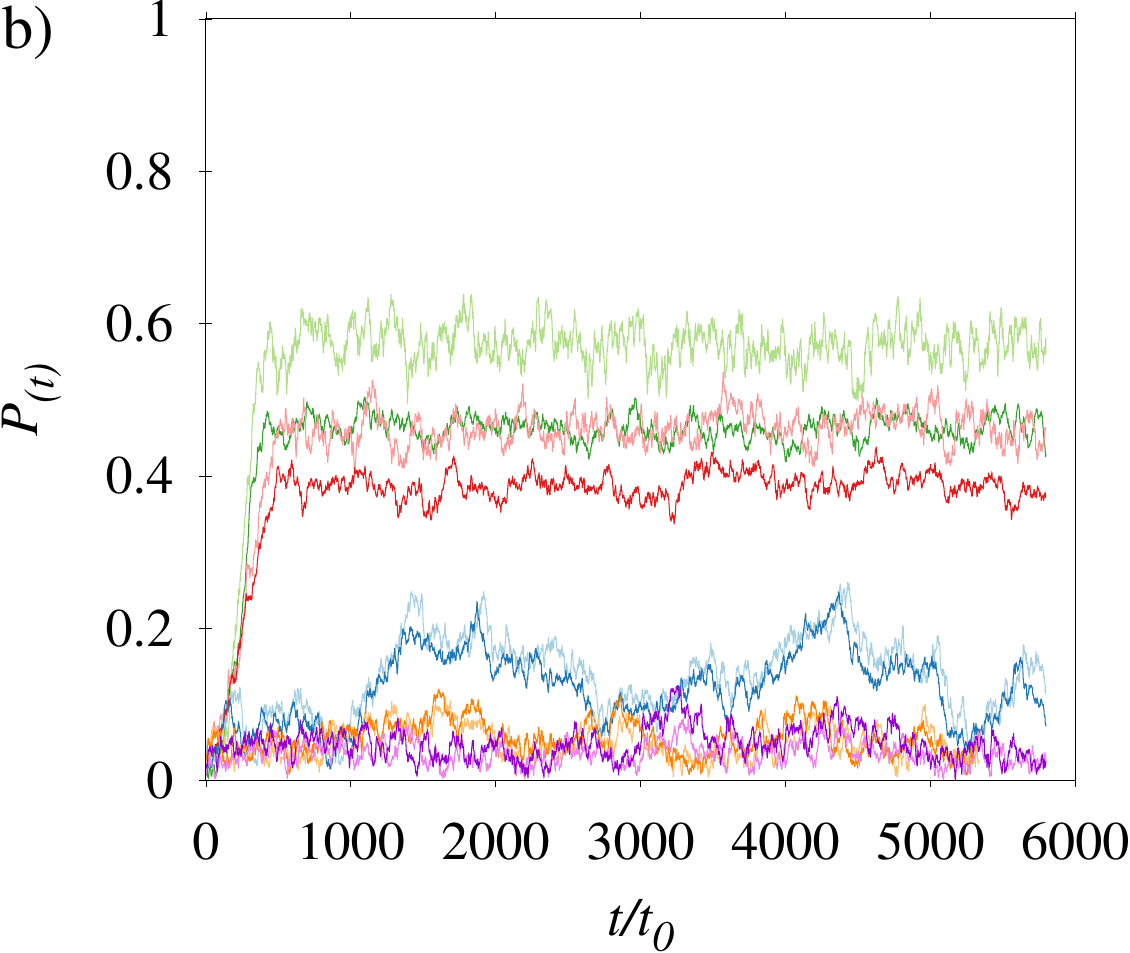}
    \caption{Time dependent polar order parameter for different values of $\chi_A$ for 3D squirmers. a) $|\beta|=0.2$ and b) $|\beta|=1.5$. Soft colors: pushers $P_A(t)$; intense colors: pullers $P_B(t)$.}
    \label{fig:PolarOrderAll_AB_time}
\end{figure}

Fig. \ref{fig:PolarOrderAll_AB_time} shows the time evolution of the polar order parameter for pushers and pullers at different mixture compositions $\chi_A$ and for two values of the activity parameter $\beta$. For weak activity, Fig. \ref{fig:PolarOrderAll_AB_time}-a) $|\beta|=0.2$, the system reaches a steady state with high polar order, and both species remain strongly aligned with no significant differences between them, whereas for more intense activity, Fig. \ref{fig:PolarOrderAll_AB_time}-b) $|\beta|=1.5$, the suspension settles into a less ordered steady state than in the weakly active case. The time evolution shows that the steady-state order depends on both composition and dipolar strength. In particular, adding a moderate pusher fraction to a puller-rich suspension can increase the observed polar order. This is consistent with a cooperative effect of the mixed hydrodynamic environment, although the time variations alone do not identify the microscopic mechanism.

\subsection{Polar order at long times}

\begin{figure*}
	\centering
	\includegraphics[width=0.42\textwidth]{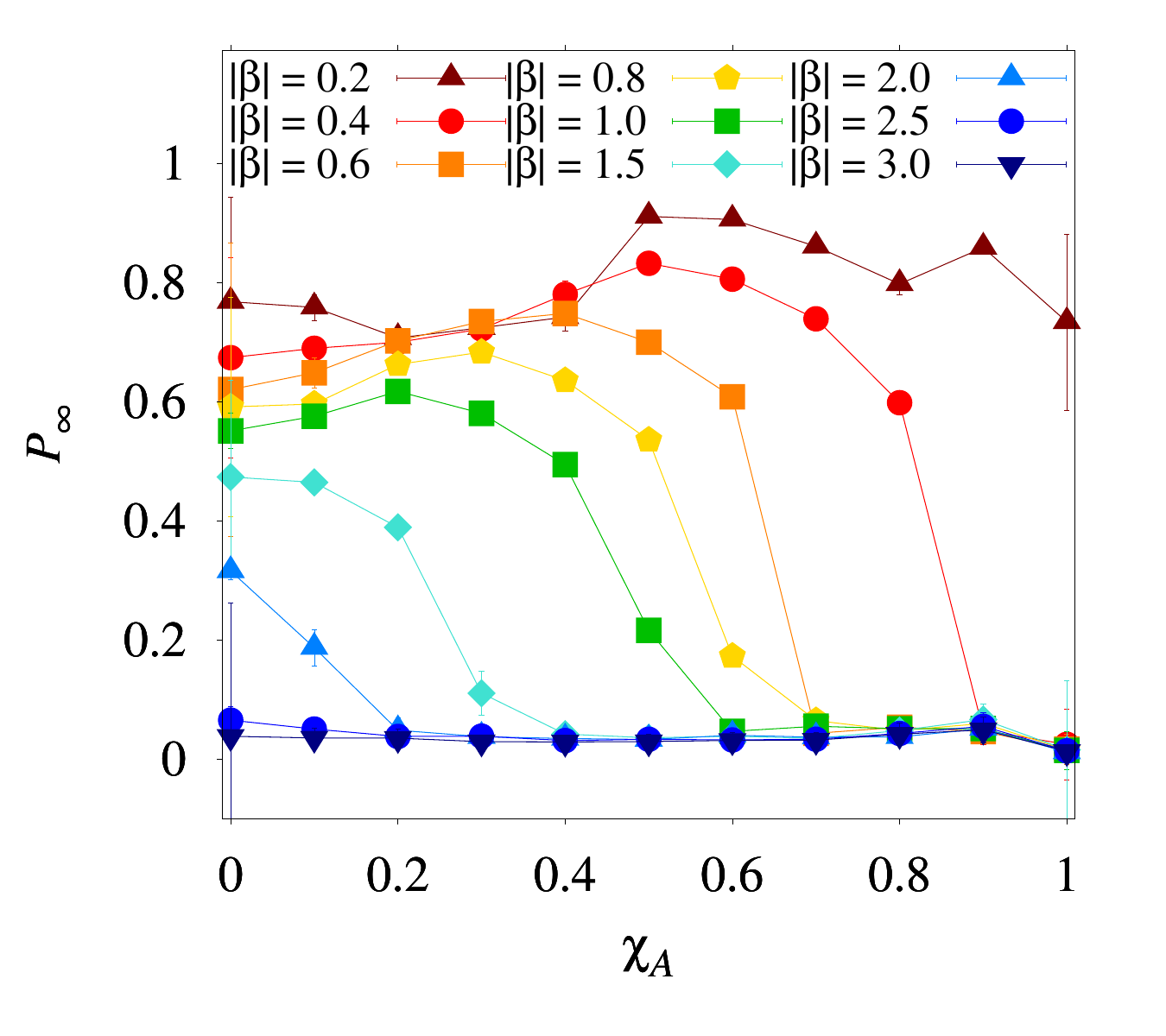}\hfill\includegraphics[width=0.56\textwidth]{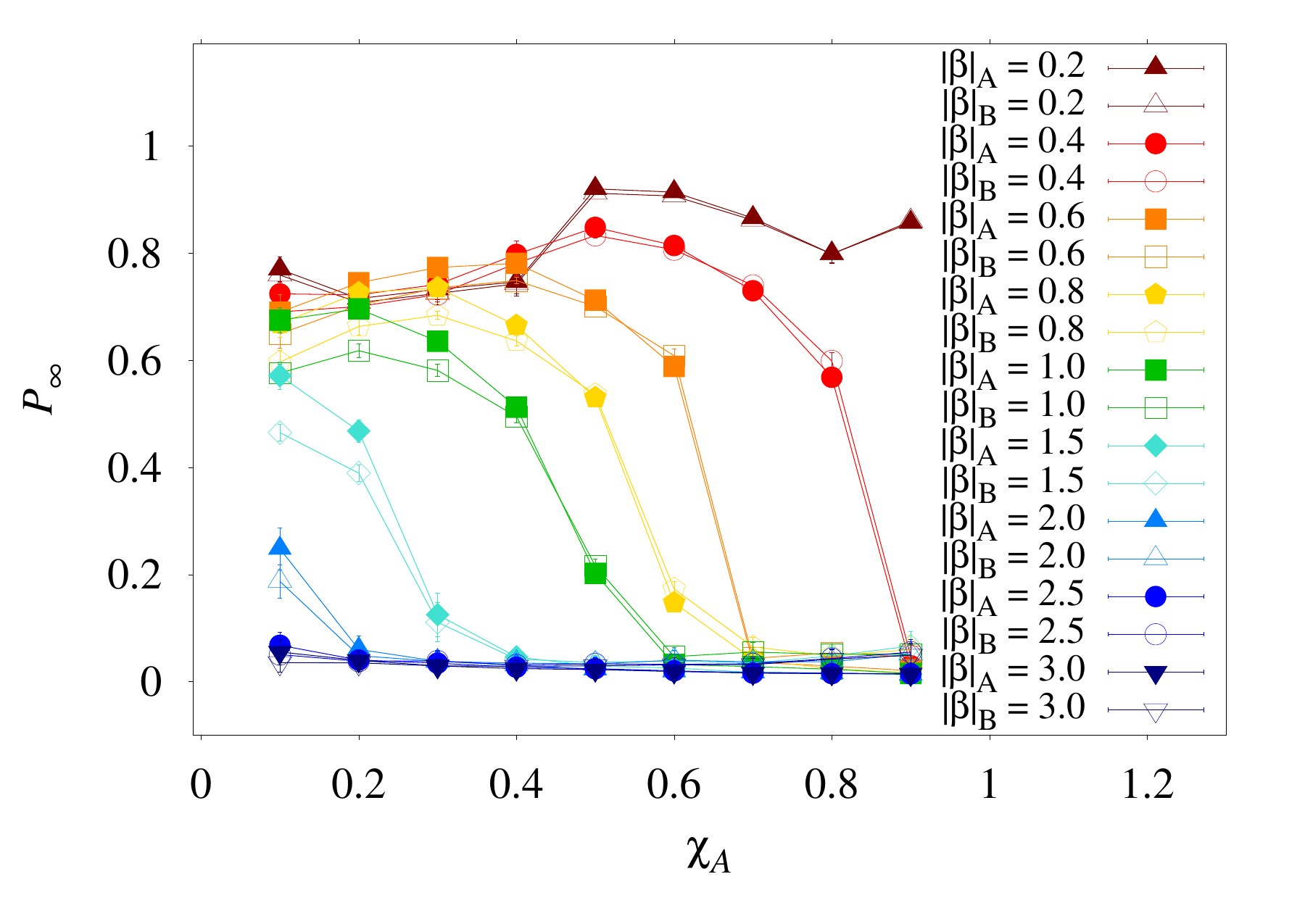}
	\caption{Long time polar order parameter in the stationary collective state $P_{\infty}$ for different values of $\chi_A$ and $\beta$ at $\phi_{3D}=0.1$. a) $P_{\infty}$ and b) for the squirmer species $P_{\infty A}$ and $P_{\infty B}$.}
	\label{fig:P_infty_betas_push_pull}
\end{figure*}

Figure~\ref{fig:P_infty_betas_push_pull} a) summarizes the long-time polar order parameter $P_\infty$ in the stationary state as a function of the pusher fraction $\chi_A$ for different values of $|\beta|$, so that larger $P_\infty$ directly reflects stronger global alignment. For weak dipolar activity ($|\beta|\lesssim 0.4$) the mixtures remain moderately to highly ordered over the whole composition range, indicating that adding pushers does not destroy the polar state. At intermediate $|\beta|$ a pronounced maximum of $P_\infty$ appears for $\chi_A$ between about 0.2 and 0.5, showing that mixtures can be more strongly aligned than either of the corresponding pure suspensions at the same activity. For larger $|\beta|$ ($|\beta|>1.5$) the suspensions are essentially disordered, except for a few cases at low pusher content $\chi_A\lesssim 0.2$, where a small polar order is observed.

Fig. \ref{fig:P_infty_betas_push_pull} b) plotting $P_{\infty A}$ and $P_{\infty B}$ separately as a function of $\chi_A$ for the $|\beta|$ values. The pusher component $P_{\infty A}$ reaches significantly larger values than the pullers $P_{\infty B}$, even when pushers are in the minority ($\chi_A < 0.5$), confirming that they act as the main carriers of polar order in the mixed suspension. The species-resolved data indicate that the pusher subpopulation can have a larger polar-order magnitude than the puller subpopulation in puller-rich mixtures; an orientational asymmetry between the two populations.

\begin{figure}
	\centering
    \includegraphics[width=\columnwidth]{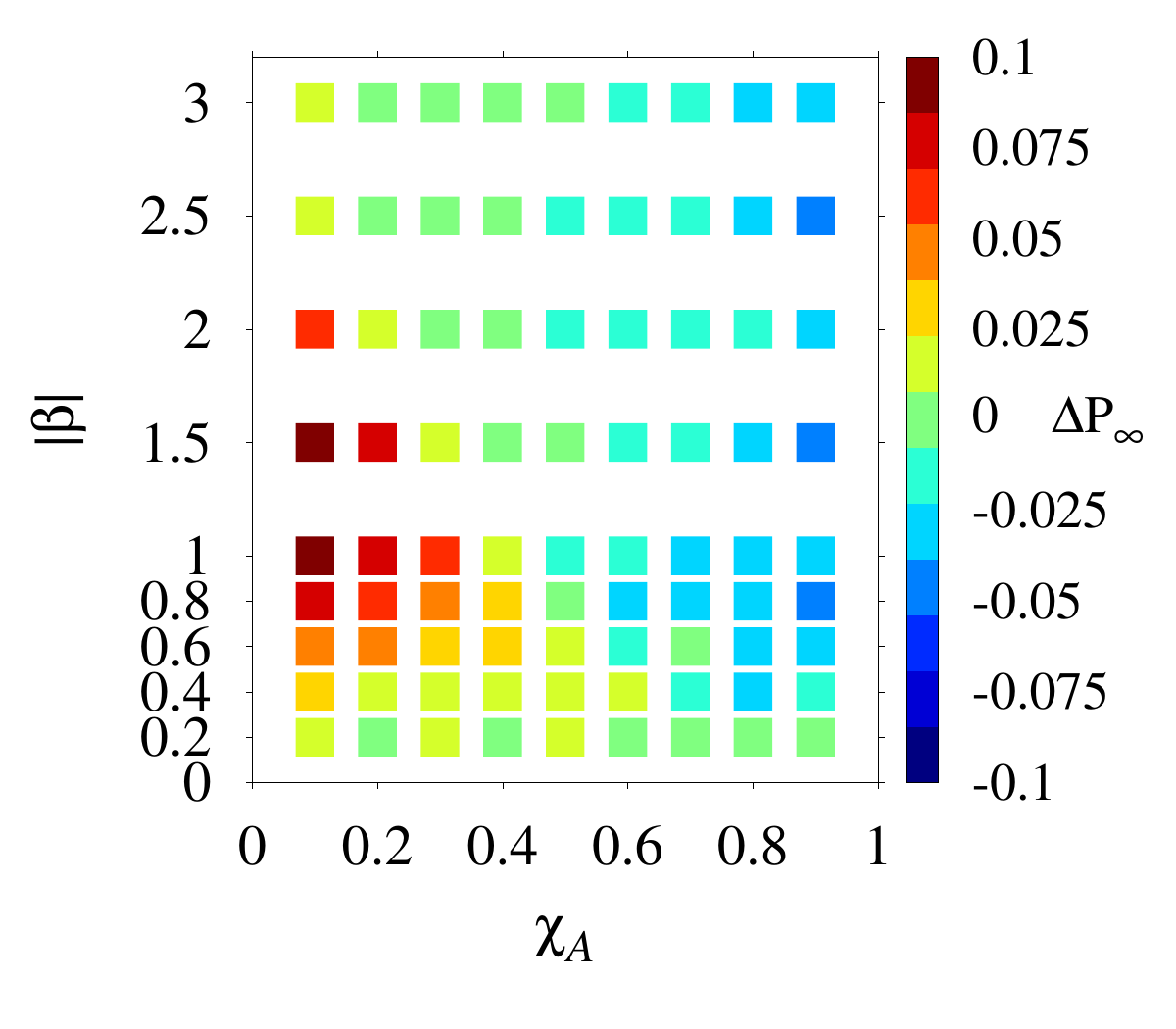}
	\caption{Difference of the average polar order parameter in the stationary collective state between the squirmer species in the mixtures, $\Delta P_{\infty}$, this value is represented in the right panel.}
	\label{fig:P_infty_push_pull_prom}
\end{figure}

Figure~\ref{fig:P_infty_push_pull_prom} quantifies the difference in stationary polar order between the two species, $\Delta P_\infty$, across the ($\chi_A$, $|\beta|$) plane, where positive values indicate that pushers are more oriented than pullers and negative values the opposite. The plot reveals broad regions where pushers significantly outperform pullers ($\Delta P_\infty > 0.05$), particularly at low-to-intermediate $\chi_A$ and moderate-to-strong $|\beta|$. This asymmetry shows that the mixed environment affects the two subpopulations differently, as the data establish a difference in their polar-order magnitudes, which emerge  from the flow field generated by the other species and their distinct local environments.

\subsection{Number-density fluctuations}

\begin{figure}[htbp]
	\centering
    \includegraphics[width=\columnwidth]{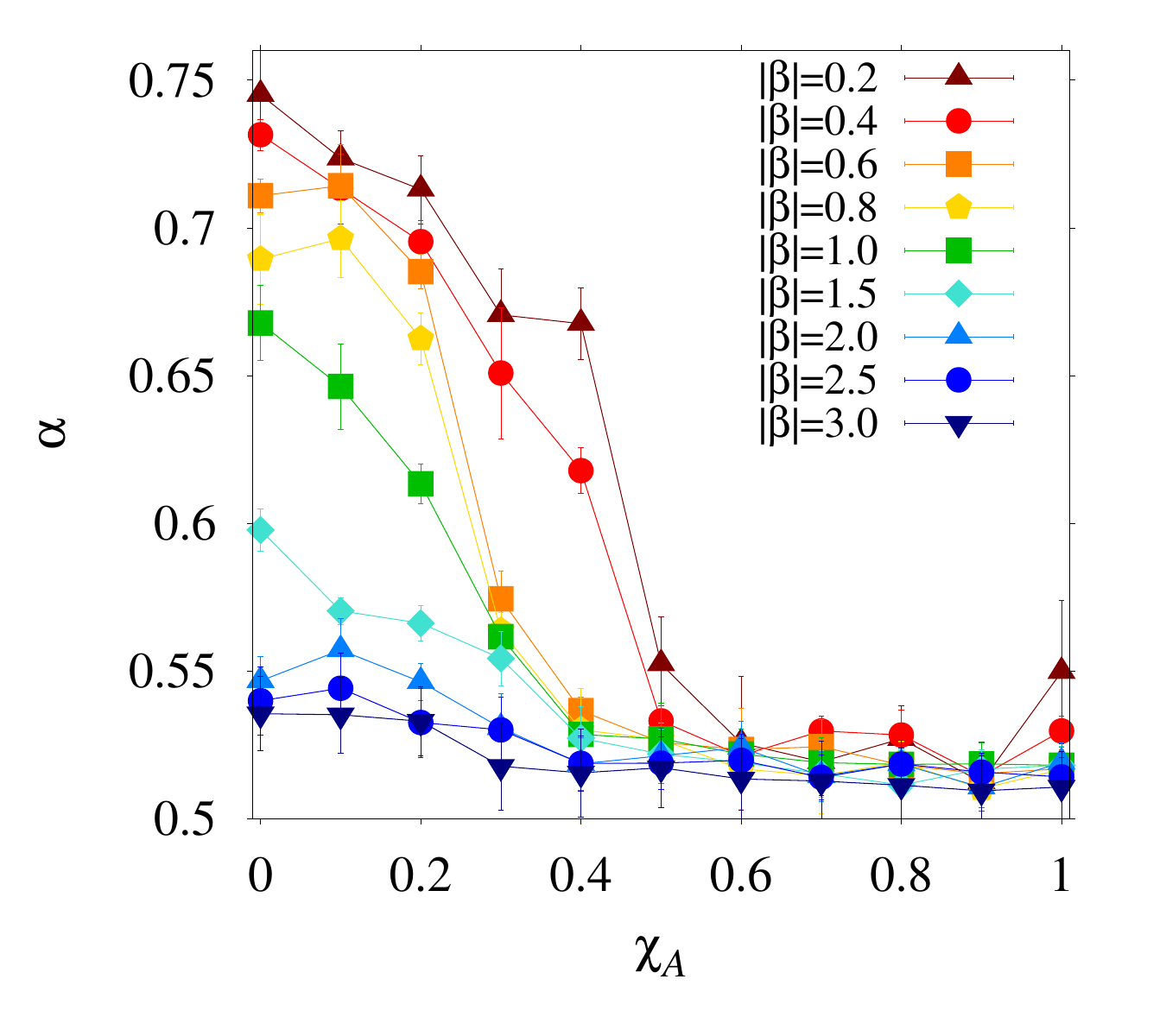}
\caption{Number-fluctuation exponent $\alpha$ in 3D at $\phi_{3D}=0.1$, extracted from $\Delta N \sim \langle N \rangle^\alpha$, as a function of the pusher fraction $\chi_A$ for different values of $|\beta|$. The composition dependence is to be compared with the non-monotonic polar-order curves in Fig.~\ref{fig:P_infty_betas_push_pull}a).}
\label{fig:alpha_betas}
\end{figure}

The number-fluctuation exponent provides a complementary measure of the spatial organization of the suspension. Figure~\ref{fig:alpha_betas} shows that, unlike the global polar order, $\alpha$ is largest for pure puller suspensions and decreases as the pusher fraction is increased. In the puller-rich limit, values as large as $\alpha\approx0.75$ are reported for $|\beta|=0.2$, whereas for $\chi_A\gtrsim0.5$ the exponent approaches values close to the uncorrelated reference, $\alpha\approx0.51$--$0.53$.

This trend is qualitatively different from the non-monotonic dependence of $P_\infty$ on composition. In particular, the mixtures with the largest polar order do not coincide with those displaying the largest number fluctuations. The data therefore indicate a partial decoupling between orientational order and density heterogeneity: adding pushers can increase global polar order while reducing the magnitude of number fluctuations. Puller-rich suspensions develop dense aggregates that limit the global alignment, and  adding pushers weakens these density inhomogeneities while allowing a more coherent global polarization to emerge. This scenario is consistent with the opposite composition trends of $P_\infty$ and $\alpha$. 

The distinction from dry polar active matter is noteworthy as  in the present hydrodynamic mixtures, enhanced polar order is not accompanied by a corresponding enhancement of number fluctuations. 

\subsection{Mixtures in quasi-2D}
In our quasi-2D simulations we consider 3D squirmer particles in a thin slab of dimensions $432\times432\times14$ lattice spacings (area $A = 432^2$), with particle radius $R_p = 2.3$ lattice spacings. This geometry retains full 3D hydrodynamics while effectively confining the swimmer positions to a plane. The packing fraction is fixed to $\phi_\text{quasi-2D} = 0.1$, where $\phi_\text{quasi-2D} = N\pi R_p^2/A$, corresponding to $N = 1150$ squirmers, and the composition of the mixture is again controlled by the pusher fraction $\chi_A$.

\begin{figure}[htbp]
	\centering
    \includegraphics[width=\linewidth]{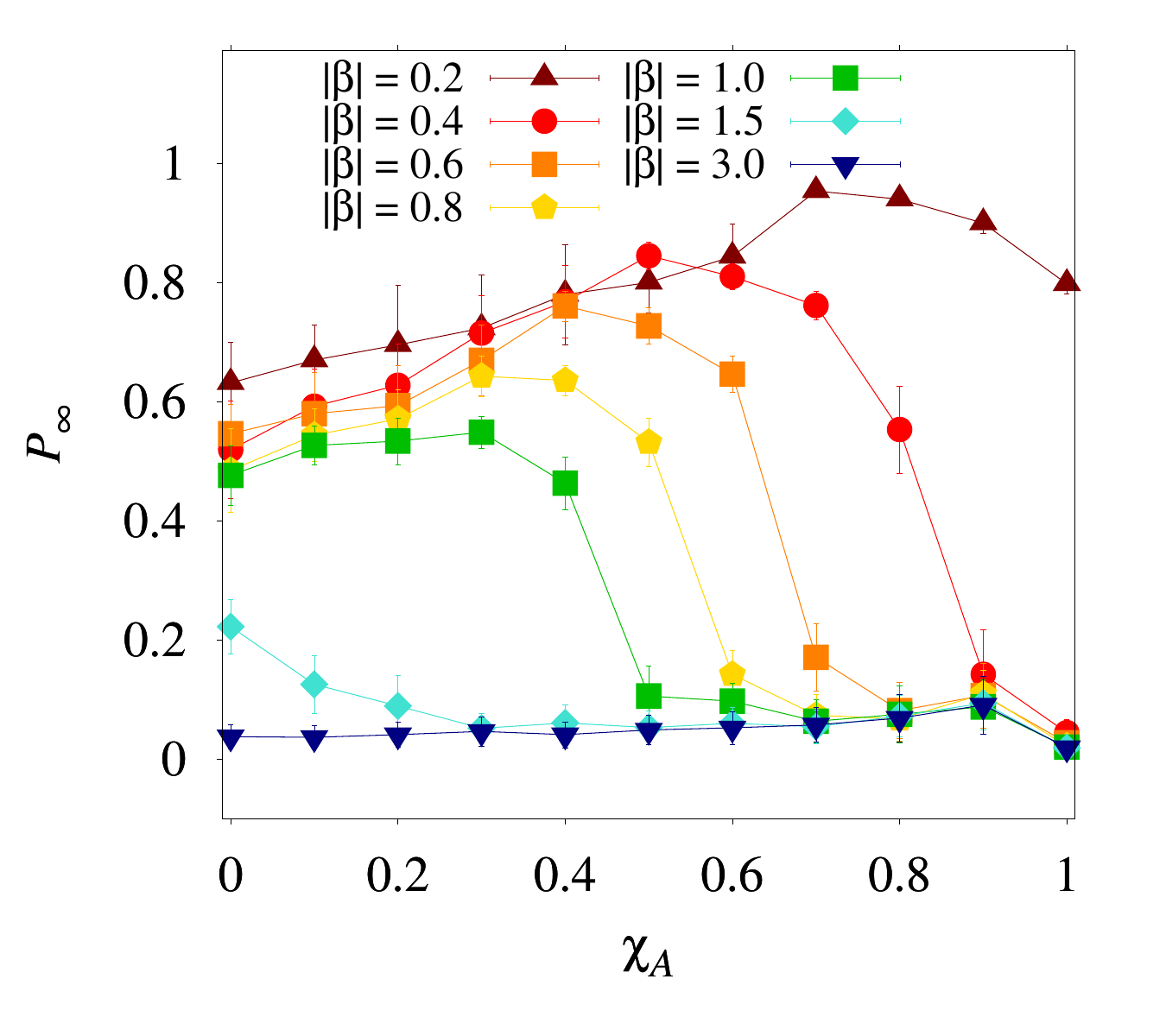}
\caption{Long-time polar order parameter $P_\infty$ in quasi-2D as a function of the pusher fraction $\chi_A$ for different values of $|\beta|$. As in 3D, mixtures display a pronounced maximum of $P_\infty$ at intermediate compositions $\chi_A \approx 0.2{-}0.5$, indicating that mixed suspensions can be more strongly aligned than the corresponding pure systems at the same activity.}
\label{fig:Polar_Values_2D}
\end{figure}

Figure~\ref{fig:Polar_Values_2D} reports the long-time polar order parameter $P_\infty$ as a function of $\chi_A$ for several values of $|\beta|$ in quasi-2D. As in 3D, weak dipolar activity leads to mixtures that remain moderately to highly ordered over the whole composition range, indicating that confinement does not destroy the polar state. For intermediate $|\beta|$ a clear non-monotonic behavior emerges: $P_\infty(\chi_A)$ develops a pronounced maximum at intermediate compositions $\chi_A \approx 0.2{-}0.5$, where mixtures are more strongly aligned than either pure pusher or pure puller suspensions at the same activity. For large $|\beta|$ the suspension becomes essentially disordered except at very small pusher contents, mirroring the 3D phase behavior. Overall, Fig.~\ref{fig:Polar_Values_2D} confirms that the composition-driven enhancement of polar order is robust under quasi-2D confinement.

\begin{figure}[htbp]
	\centering
    \includegraphics[width=\linewidth]{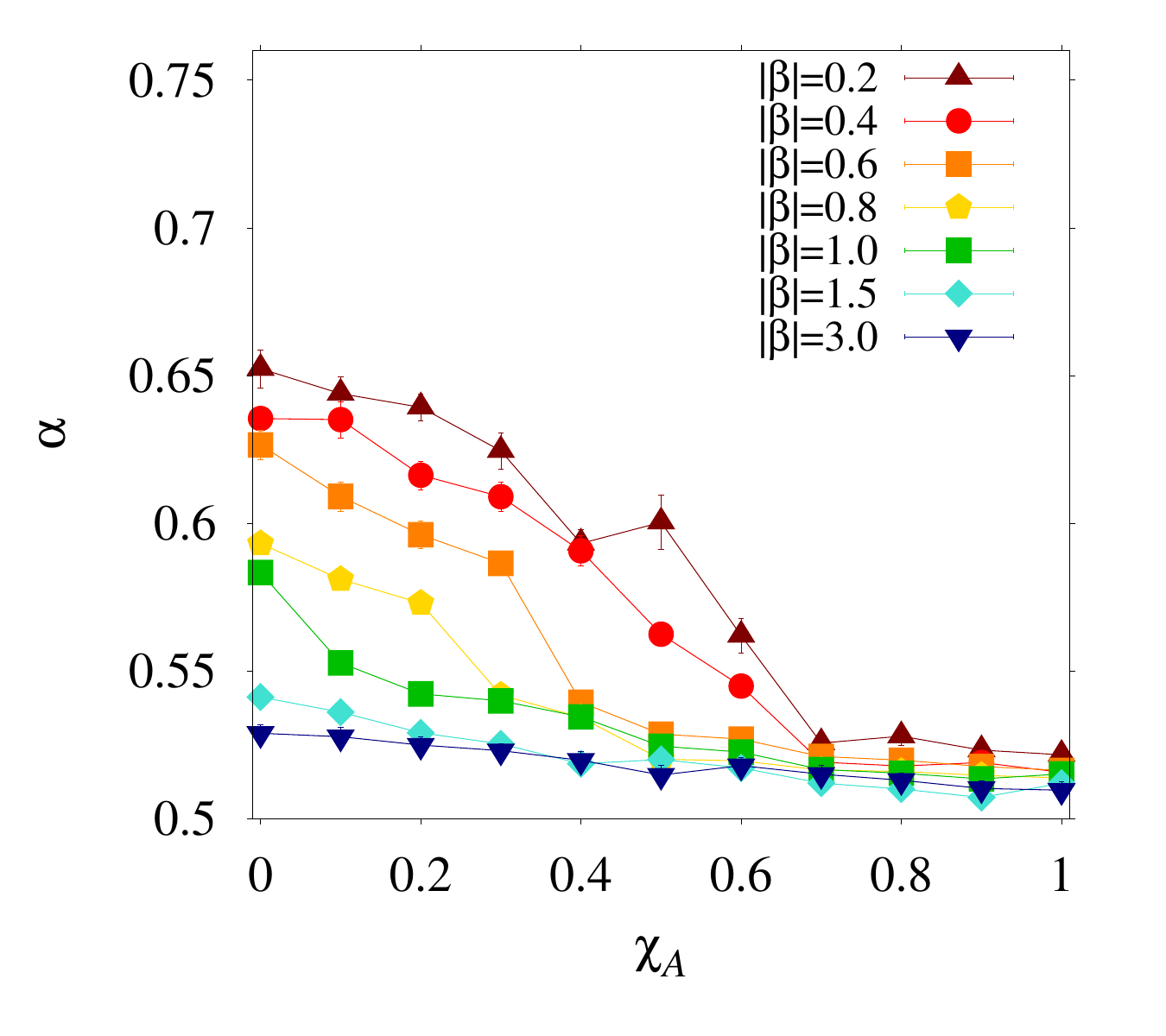}
\caption{Number-fluctuation exponent $\alpha$ in quasi-2D, extracted from $\langle \Delta N \rangle \sim \langle N \rangle^\alpha$, as a function of $\chi_A$ for different values of $|\beta|$. The composition dependence is to be compared with the non-monotonic polar-order curves in Fig.~\ref{fig:Polar_Values_2D}.}
\label{fig:alpha_values_2D}
\end{figure}

Figure~\ref{fig:alpha_values_2D} shows the number-fluctuation exponent for the quasi-2D mixtures. As in 3D, the reported trend is that $\alpha$ is largest in puller-rich suspensions and decreases as pushers are added. Thus, the quasi-2D data are consistent with the separation between the composition dependence of polar order and that of density fluctuations. 

Taken together, Figs.~\ref{fig:Polar_Values_2D} and \ref{fig:alpha_values_2D} indicate that the non-monotonic enhancement of polar order and the distinct composition dependence of density fluctuations also occur under quasi-2D confinement. This qualitative persistence suggests that the effect is not restricted to the three-dimensional geometry studied here.

\subsection{Dependence on packing fraction}

While the results on $\phi_{3D} = 0.1$ represents a regime where hydrodynamic interactions are significant but particles remain mobile, it is crucial to examine how collective behavior depends on particle concentration. This section explores suspensions at three additional packing fractions, revealing a striking and counterintuitive finding: the pusher dominance phenomenon is most pronounced in $\phi_{3D} = 0.03 $ and $ 0.1$, and diminishes or disappears entirely $\phi_{3D} = 0.18$ and $0.25$.

\begin{figure*}
	\centering
	\includegraphics[width=0.49\textwidth]{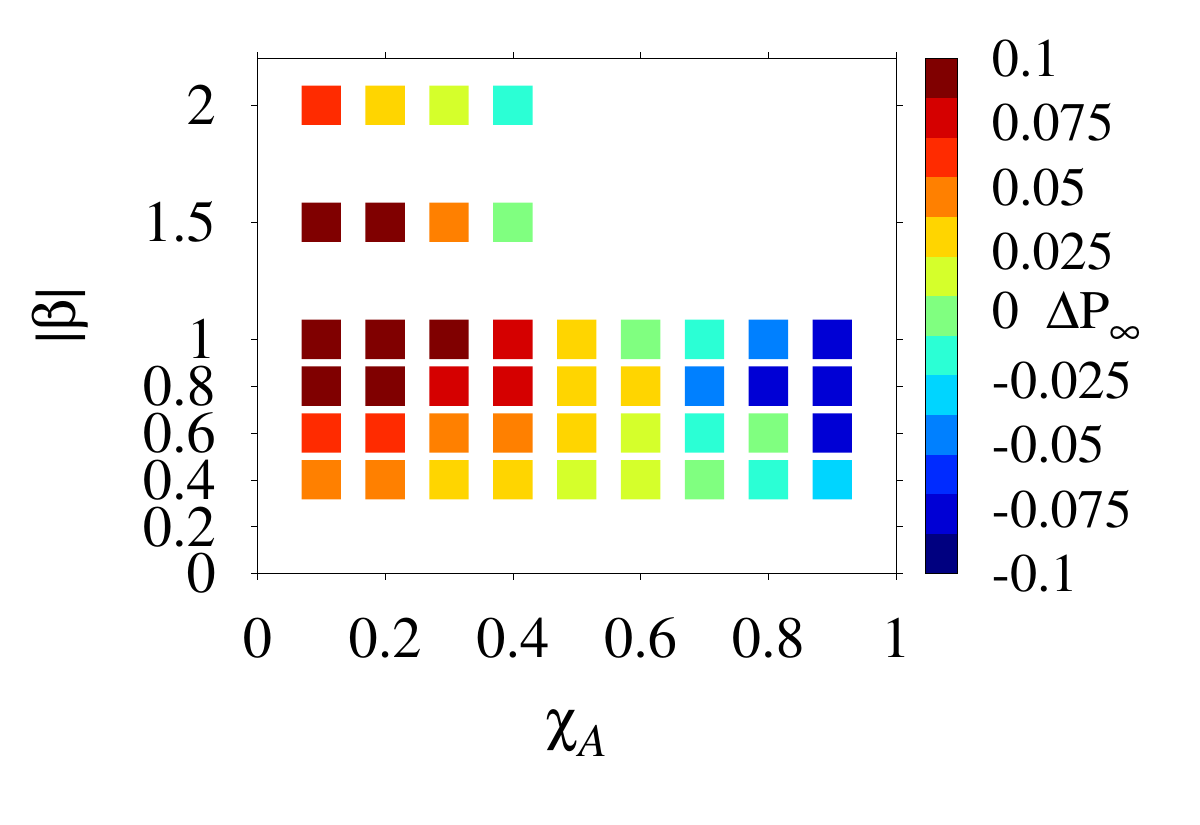}\hfill\includegraphics[width=0.49\textwidth]{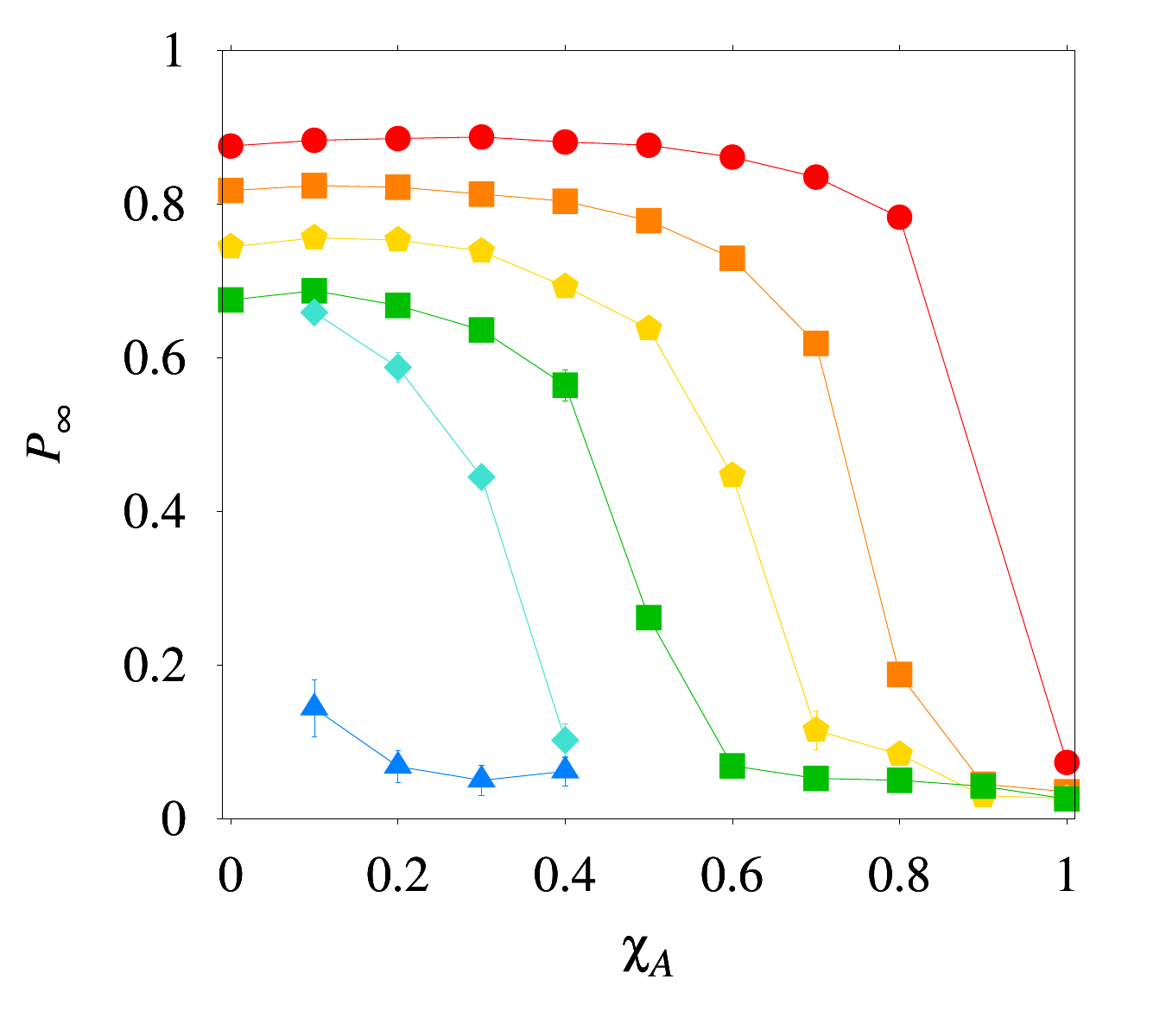}\\
	\includegraphics[width=0.49\textwidth]{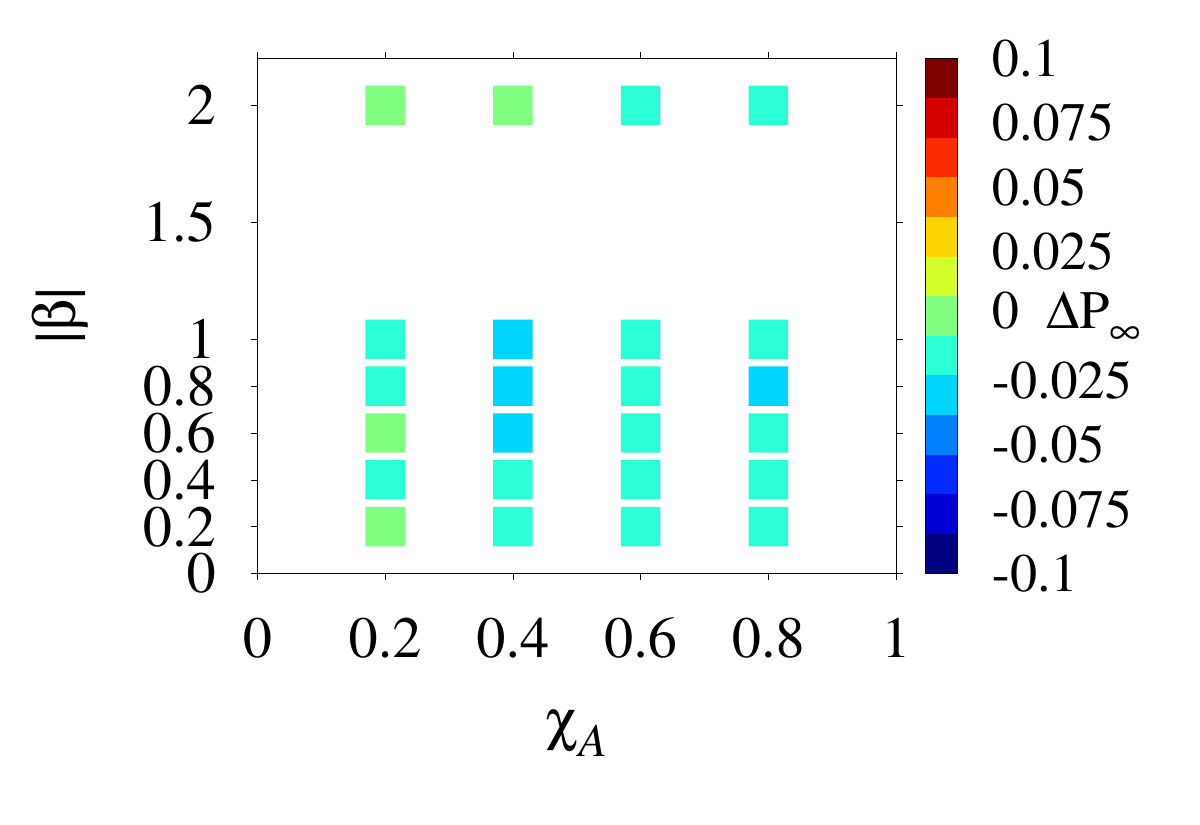}\hfill\includegraphics[width=0.49\textwidth]{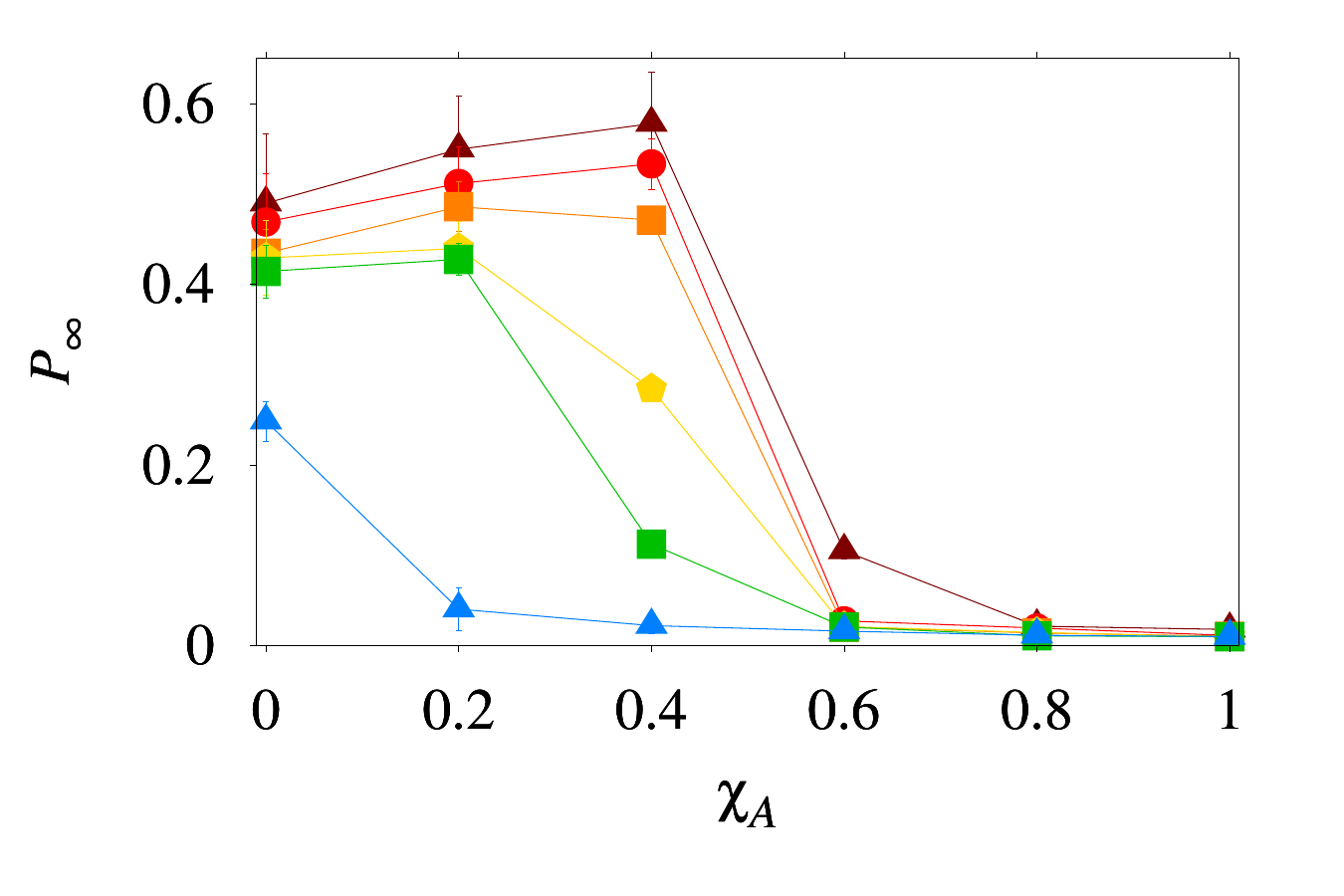}\\
	\includegraphics[width=0.49\textwidth]{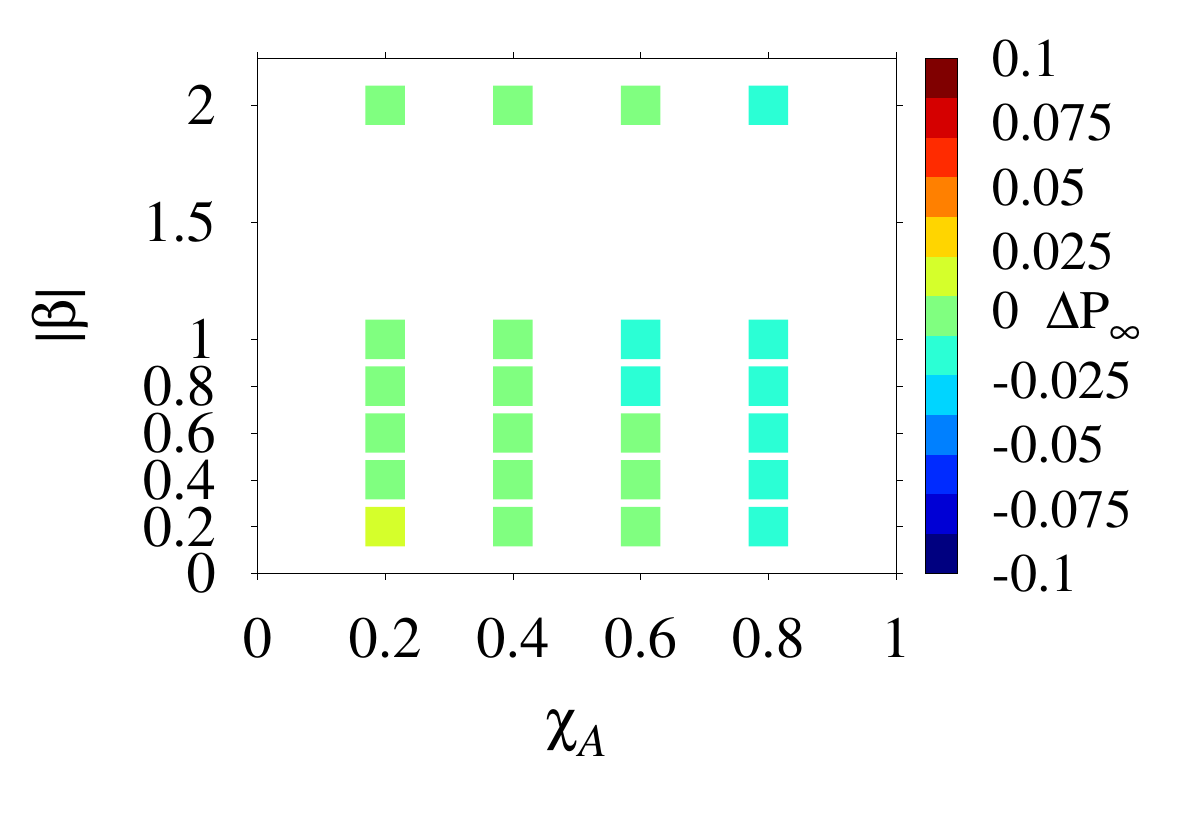}\hfill\includegraphics[width=0.49\textwidth]{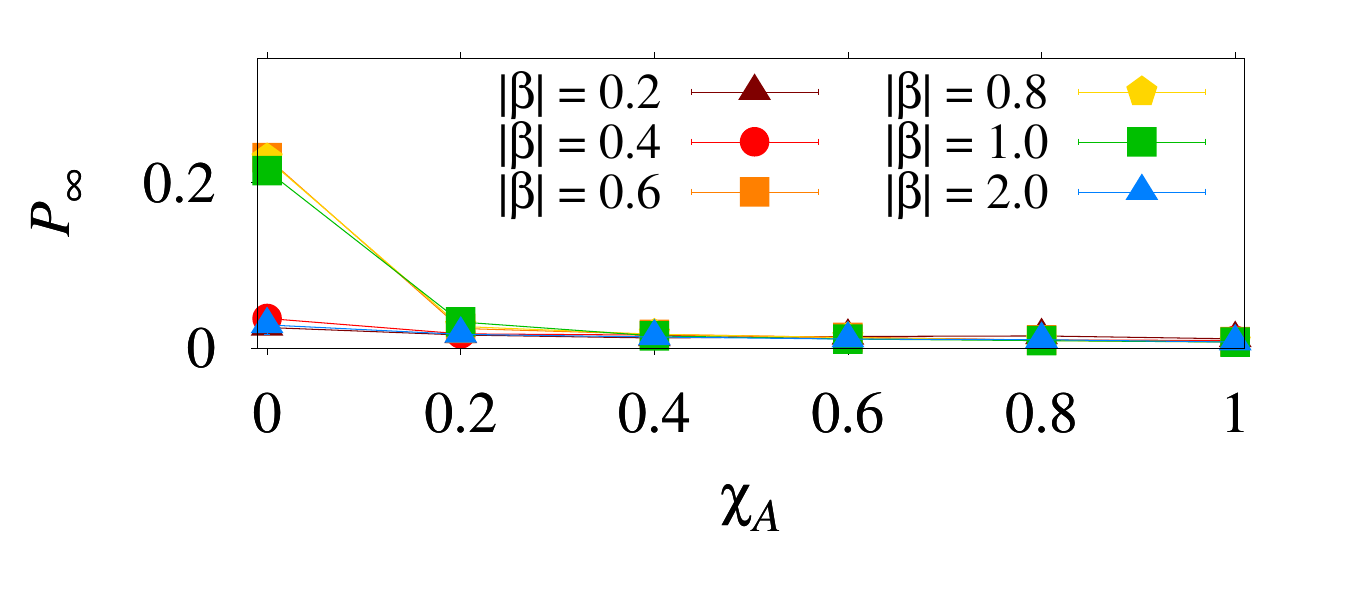}
	\caption{a), b) and c) Difference of the average polar order parameter in the stationary collective state between the squirmer species in the mixtures 3D at $\phi_{3D}=0.03, 0.18$ and $0.25$, $\Delta P_{\infty}$, this value is represented in the right panel. d), e) and f) Long time polar order parameter in the stationary collective state $P_{\infty}$ at $\phi_{3D}=0.03, 0.18$ and $0.25$, for different values of $\chi_A$ and $\beta$.}
    \label{fig:Packing_fraction}
\end{figure*}

Figure~\ref{fig:Packing_fraction} presents the alignment difference $\Delta P_{\infty}$ (left panels) and global polar order $P_{\infty}$ (right panels) as functions of composition $\chi_A$ and activity $|\beta|$ for three packing fractions: $\phi_{3D} = 0.03, 0.18$ and $0.25$. The results reveal a non-monotonic and unexpected density dependence.

\section{Discussion}
\label{sec:discussion}

\subsection{Composition as a control parameter for polar order}

The central result of this work is that, at fixed packing fraction and fixed stresslet magnitude $|\beta|$, the pusher fraction $\chi_A$ controls the collective state of the suspension non-trivially. Adding pushers to a polar puller suspension does not simply degrade its order. For $0.2\le|\beta|\le 1.0$ at $\phi_{3D}=0.1$, $P_\infty(\chi_A)$ first increases, reaches a maximum and only then collapses (Fig.~\ref{fig:P_infty_betas_push_pull}a). The gain over the pure-puller value is largest for weak stresslets, from $P_\infty\approx0.77$ to $\approx0.91$ at $|\beta|=0.2$ and from $\approx0.67$ to $\approx0.83$ at $|\beta|=0.4$, and it decreases steadily with $|\beta|$ (from $\approx0.55$ to $\approx0.62$ at $|\beta|=1.0$). For $|\beta|\ge1.5$ no enhancement is found and $P_\infty$ decreases monotonically with $\chi_A$. Under quasi-2D confinement the effect is even stronger, with relative gains of up to $\sim\!60\%$ (e.g.\ $P_\infty\approx0.52\to0.85$ at $|\beta|=0.4$; Fig.~\ref{fig:Polar_Values_2D}).

Two systematic trends organize these data. First, the composition $\chi_A^{*}$ that maximizes $P_\infty$ moves towards smaller pusher fractions as $|\beta|$ grows: in 3D, $\chi_A^{*}\approx0.5$ for $|\beta|=0.2$--$0.4$, $\approx0.4$ for $|\beta|=0.6$, $\approx0.3$ for $|\beta|=0.8$ and $\approx0.2$ for $|\beta|=1.0$, with the same ordering in quasi-2D. Second, the pusher fraction $\chi_A^{c}$ at which global order is lost decreases in the same way, from $\chi_A^{c}\approx0.85$ at $|\beta|=0.4$ to $\chi_A^{c}\approx0.15$ at $|\beta|=2.0$, while the weakest stresslet studied, $|\beta|=0.2$, stays polar across the whole composition range.

A simple way to rationalize the location of the optimum is to note that, at equal $|\beta|$ for both species, the composition-averaged stresslet is $\bar\beta=|\beta|(1-2\chi_A)$, which vanishes at $\chi_A=1/2$. In a mean-field picture the equimolar mixture would therefore behave as a suspension of neutral squirmers, which are known to develop strong polar order, generally stronger than that of pushers or pullers~\cite{Ishikawa2008,alarcon2013spontaneous,Yoshinaga2017}. This picture is consistent with the weak-stresslet data ($|\beta|\le0.4$), where the maximum of $P_\infty$ indeed lies close to $\chi_A=1/2$. It fails, however, for stronger stresslets, where order collapses \emph{before} the stresses are balanced. Far-field cancellation of the pusher and puller contributions is known to hold for point-like swimmers: Bárdfalvy \emph{et al.} showed that two-point hydrodynamic correlations of 1:1 pusher--puller mixtures coincide with those of non-interacting swimmers, and that active turbulence is absent whenever pullers are at least as numerous as pushers~\cite{Bardfalvy2020}. Our simulations resolve the near field of finite-size squirmers, and the shift of $\chi_A^{*}$ with $|\beta|$ indicates that the pair-level, near-field interactions between unlike swimmers, which do not cancel on average, become decisive as $|\beta|$ increases. In line with this, Palmer \emph{et al.} found that ``activity-balanced'' mixtures with zero mean extra stress can still become unstable at finite wavelengths~\cite{Palmer2022}. Fully resolved simulations of chiral squirmer pairs point in the same direction: bound pair states form only for unlike (pusher--puller) pairs, and never for pusher--pusher or puller--puller pairs~\cite{LaraChavero2026thesis}. Although those simulations include chirality and a rotlet dipole, absent from the present axisymmetric squirmers, they support the view that near-field interactions between unlike swimmers differ qualitatively from those between like ones. A natural test of this interpretation would be to compare mixtures with pure suspensions of squirmers having the same $\bar\beta$.

Our results also extend previous work on binary pusher--puller mixtures. Using a minimal force-dipole model with Rotne--Prager hydrodynamics in a monolayer, Pessot \emph{et al.} found that polar order was largely preserved up to pusher:puller ratios of about $1{:}2$, but did not report an enhancement of the global order above the pure-puller value~\cite{Pessot2018}; a dynamical density functional description of the same model predicts a threshold in the puller fraction and in their propulsion strength for collective motion to emerge~\cite{Hoell2019}. The composition window that we find for order, $\chi_A\lesssim0.5$ for $|\beta|\approx1$, agrees with these studies. The non-monotonic enhancement of $P_\infty$ is, to our knowledge, not captured by far-field models, which points again to near-field squirmer interactions, resolved here with the lattice Boltzmann method, as the origin of the effect.

\subsection{Species asymmetry}

The species-resolved order parameters show that, in the ordered regime, minority pushers are more aligned than the pullers that surround them: $\Delta P_\infty$ reaches $\approx+0.1$ for $\chi_A=0.1$ and $|\beta|=1.0$--$1.5$, and exceeds $0.05$ for $\chi_A\lesssim0.3$ at $0.6\le|\beta|\le1.5$ (Fig.~\ref{fig:P_infty_push_pull_prom}). Pessot \emph{et al.} reported the same local effect for pushers embedded in a puller majority~\cite{Pessot2018}, which suggests that it is a robust feature of pusher--puller hydrodynamics rather than a model-specific result. A plausible mechanism is that the contractile flow around pullers, which draws fluid in along the swimming axis and expels it laterally, provides an aligning background that the extensile flow of an isolated pusher does not disrupt when pushers are dilute. The opposite hierarchy is not found: once pushers are the majority, global order is lost.

When comparing species of different size $N_s$, the finite-number contribution to $P_{\infty s}$ must be taken into account. For $N_s$ independent, randomly oriented swimmers, $\langle P\rangle\simeq\sqrt{8/(3\pi N_s)}$, which gives $\approx0.016$ for $N=3400$, consistent with the value measured for pure pushers at large $|\beta|$. In the disordered regime this baseline alone produces $\Delta P_\infty\approx\pm0.033$ at $\chi_A=0.1$ and $0.9$ for $\phi_{3D}=0.1$, and $\approx\pm0.06$ for $\phi_{3D}=0.03$, where the total number of particles is smaller. The negative values of $\Delta P_\infty$ observed at large $\chi_A$, where both species are disordered, are fully accounted for by this effect and should not be interpreted as puller dominance. In contrast, in the ordered states the finite-number bias is below $0.01$ for all compositions studied, so the positive $\Delta P_\infty\approx0.05$--$0.1$ at low $\chi_A$ reflects a genuine orientational asymmetry between the species.

\subsection{Density fluctuations and the decoupling of order from heterogeneity}

The number-fluctuation exponent behaves differently from the polar order. In both 3D and quasi-2D, $\alpha$ is largest for pure puller suspensions ($\alpha\approx0.75$ at $|\beta|=0.2$ in 3D and $\approx0.65$ in quasi-2D) and decreases as the pusher fraction is increased, approaching values close to the uncorrelated reference, $\alpha\approx0.51$--$0.53$, for $\chi_A\gtrsim0.5$ (Figs.~\ref{fig:alpha_betas} and \ref{fig:alpha_values_2D}). In contrast, the global polar order can reach its maximum at an intermediate pusher fraction. The most ordered mixtures are therefore not those with the largest number fluctuations, showing a partial decoupling between orientational order and density heterogeneity in  hydrodynamic mixtures. Puller-rich suspensions tend to form dense aggregates, which hinder the development of global polar order. Adding pushers may weaken these density inhomogeneities, allowing the system to develop a more coherent polarization. This interpretation is consistent with the opposite trends observed for $P_\infty$ and $\alpha$. This decoupling contrasts with the common association between polar order and giant number fluctuations in dry active matter~\cite{Narayan2007,Zhang2010,Dey2012}. It suggests that hydrodynamic interactions may alter the coupling between density and orientational degrees of freedom. 

\subsection{Dependence on packing fraction}

The composition effects depend strongly on concentration (Fig.~\ref{fig:Packing_fraction}). In the most dilute case, $\phi_{3D}=0.03$, puller-rich mixtures remain highly ordered over a broad plateau that extends to $\chi_A\approx0.6$--$0.8$ for $|\beta|\le0.6$, and the species asymmetry at small $\chi_A$ is pronounced. At $\phi_{3D}=0.18$ a modest non-monotonic enhancement of $P_\infty$ persists (e.g.\ from $\approx0.49$ to $\approx0.58$ at $|\beta|=0.2$), but $\Delta P_\infty$ is negligible and order is lost for $\chi_A\gtrsim0.6$ at all $|\beta|$. At $\phi_{3D}=0.25$ only pure puller suspensions with $0.6\le|\beta|\le1.0$ retain weak polar order ($P_\infty\approx0.2$), and a $20\%$ pusher fraction is sufficient to destroy it. The characteristic centre-to-centre distance, $d=(4\pi R_p^3/3\phi_{3D})^{1/3}$, gives a nominal surface gap $d-2R_p$, which decreases from $\approx3.2R_p$ at $\phi_{3D}=0.03$ to $\approx1.5R_p$ at $0.1$, $\approx0.9R_p$ at $0.18$ and $\approx0.6R_p$ at $0.25$.  The decrease in $d$ is consistent with more frequent close encounters and a growing role for short-range interactions. The positive $\Delta P_\infty$ at $\phi_{3D}=0.03$ arises in ordered states, and  the negative values found at large $\chi_A$ for this packing fraction, by contrast, are expected from the random-orientation baseline discussed above.

\subsection{Limitations and outlook}

Some limitations of the present study should be noted. All simulations were performed for a single box size, so we cannot assess how $P_\infty$, $\alpha$ and the location of $\chi_A^{c}$ scale with system size, an issue that is particularly relevant for long-range polar order in quasi-2D. Both species have the same $|\beta|$ and the same swimming speed; mixtures with unequal stresslets or speeds, as considered in continuum models~\cite{Palmer2022}, would allow the role of the averaged stresslet $\bar\beta$ to be tested independently of composition. Finally, our swimmers are athermal spheres without rotational noise, and the species asymmetry would be best quantified after subtracting the finite-number baseline or by normalizing $P_{\infty s}$ with $\sqrt{N_s}$. Finally, the mechanism proposed above is consistent with the measured $P_\infty$ and $\alpha$ but still needs to be confirmed by a direct cluster analysis.

From a broader perspective, pusher--puller mixtures are a natural realization of non-reciprocal active mixtures: the flow field that a pusher imposes on a puller differs from the one it receives, so the effective interactions between species break action--reaction symmetry~\cite{Fruchart2021,Dinelli2023}. Recent work has shown that non-reciprocal alignment alone can generate asymmetric clustering in active mixtures~\cite{Kreienkamp2024}, and the species hierarchy found here may be an example of this effect mediated by hydrodynamics. On the experimental side, mixed-species bacterial swarms show that species composition sets the dynamical scales of the collective~\cite{Jose2022} and leads to an interplay of mixing and segregation~\cite{Natan2022}, while biflagellates such as \emph{Chlamydomonas} alternate between pusher- and puller-like flows during their beat cycle~\cite{Klindt2015}. Extending the present analysis to viscoelastic media, where composition and fluid elasticity have recently been shown to act together on the clustering of pusher--puller mixtures~\cite{Zhang2025}, and to time-dependent or switchable stresslets, are natural next steps.

\section{Conclusions}

We have used lattice-Boltzmann simulations of finite-size squirmers to study how the composition of pusher--puller mixtures affects collective orientational order and number-density fluctuations. At fixed packing fraction, the global polar order depends non-monotonically on the pusher fraction. Over a range of dipolar activities, intermediate mixtures can be more strongly ordered than either of the two pure suspensions. This enhancement is also found in the quasi-two-dimensional geometry considered here, although its magnitude and the range of compositions over which it occurs depend on activity and packing fraction.

This result cannot be explained by the mean active stress alone. In symmetric mixtures, the average stresslet vanishes at the equimolar composition, but the individual swimmers still have finite stresslets and continue to interact hydrodynamically. The enhanced polar order at intermediate compositions therefore shows that the average dipolar activity is not sufficient to describe the collective behavior of finite-size mixtures. The hydrodynamic interactions between individual swimmers, including their many-body effects, remain important even when the mean stresslet is zero.

Polar order and density fluctuations also show different dependences on composition. Number fluctuations are strongest in puller-rich suspensions and decrease as the pusher fraction increases, whereas polar order can reach a maximum at intermediate compositions. Thus, the mixtures with the strongest polar order are not necessarily those with the largest density fluctuations. One possible explanation is that adding pushers reduces the density aggregates found in puller-rich suspensions, allowing the system to develop stronger global polar order. This interpretation is consistent with the opposite trends of $P_\infty$ and $\alpha$, and suggests that orientational order is not simply determined by the degree of density heterogeneity.

The effect of mixing also depends on packing fraction. As the suspension becomes denser, the range of compositions over which mixing enhances polar order becomes narrower. The enhancement is therefore not a general property of pusher--puller mixtures, but depends on both activity and density. Taken together, these results show that mixing swimmers with opposite stresslets can promote collective polar order, even when their average active stress vanishes.

\begin{acknowledgments}
This work was possible
thanks to the access to MareNostrum Supercomputer at Barcelona Supercomputing Center (BSC). This article is based upon work from COST Action MP1305, supported by COST (European
Cooperation in Science and Technology). This work was supported by
FIS2016-78847-P of the MINECO and the UCM/ Santander PR26/16-10B-2. IP acknowledges MINECO and DURSI for financial
support under projects PID2024-156516NB-I00, funded by
MICIU/AEI/10.13039/501100011033 and Program Icrea Acad\`emia, respectively.

\end{acknowledgments}

\section*{Author Declarations}
\subsection*{Conflict of Interest}
The authors have no conflicts to disclose.

\subsection*{Author Contributions}

\textbf{Z.Z. Lara-Chavero}: Conceptualization (supporting); Data curation (lead); Formal analysis (equal); Investigation (lead); Methodology (supporting); Software (equal); Visualization (lead); Writing -- original draft (equal); Writing -- review \& editing (equal).

\textbf{I. Pagonabarraga}: Conceptualization (equal); Formal analysis (equal); Funding acquisition (lead); Investigation (supporting); Methodology (equal); Resources (lead); Supervision (equal); Writing -- original draft (equal); Writing -- review \& editing (equal).

\textbf{F. Alarc\'on}: Conceptualization (equal); Formal analysis (equal); Investigation (supporting); Methodology (equal); Software (equal); Supervision (equal); Writing -- original draft (equal); Writing -- review \& editing (equal).

\section*{Data Availability Statement}

The data that support the findings of this study are available from the corresponding author upon reasonable request.


\bibliography{referencesZ}

@PREAMBLE{
 "\providecommand{\noopsort}[1]{}" 
 # "\providecommand{\singleletter}[1]{#1}%" 
}

@article{Evans11,
  author = {Evans, Arthur A. and Ishikawa, Takuji and Yamaguchi, Takami and Lauga, Eric},
  title = {Orientational order in concentrated suspensions of spherical microswimmers},
  journal = {Physics of Fluids},
  volume = {23}, number = {11}, pages = {111702}, year = {2011},
  doi = {10.1063/1.3660268}
}

@article{VMD_cite,
  author={William Humphrey and Andrew Dalke and Klaus Schulten},
  title={{VMD} -- {V}isual {M}olecular {D}ynamics},
  journal={Journal of Molecular Graphics},
  year=1996,
  volume=14,
  pages={33-38},
  note={},
  tbstatus={Published.},
  techrep={},
  tbreference={222}
}

@article{Adhikari2005,
  author  = {Adhikari, R. and Stratford, K. and Cates, M. E. and Wagner, A. J.},
  title   = {Fluctuating lattice {B}oltzmann},
  journal = {Europhysics Letters},
  volume  = {71},
  number  = {3},
  pages   = {473--479},
  year    = {2005},
  doi     = {10.1209/epl/i2004-10542-5}
}

@article{NMWiz_vmd,
author = {Bakan, Ahmet and Meireles, Lidio M. and Bahar, Ivet},
title = {ProDy: Protein Dynamics Inferred from Theory and Experiments},
journal = {Bioinformatics},
volume = {27},
number = {11},
pages = {1575-1577},
year = {2011},
doi = {10.1093/bioinformatics/btr168},
URL = {http://dx.doi.org/10.1093/bioinformatics/btr168},
}

@article{bechinger2016active,
	title={Active particles in complex and crowded environments},
	author={Bechinger, Clemens and Di Leonardo, Roberto and L{\"o}wen, Hartmut and Reichhardt, Charles and Volpe, Giorgio and Volpe, Giovanni},
	journal={Reviews of Modern Physics},
	volume={88},
	number={4},
	pages={045006},
	year={2016},
	publisher={APS}
}

@article{elgeti2015physics,
	title={Physics of microswimmers—single particle motion and collective behavior: a review},
	author={Elgeti, Jens and Winkler, Roland G and Gompper, Gerhard},
	journal={Reports on progress in physics},
	volume={78},
	number={5},
	pages={056601},
	year={2015},
	publisher={IOP Publishing}
}

@article{alarcon2013spontaneous,
  author = {Alarc{\'o}n, Francisco and Pagonabarraga, Ignacio},
  title = {Spontaneous aggregation and global polar ordering in squirmer suspensions},
  journal = {Journal of Molecular Liquids},
  volume = {185}, pages = {56--61}, year = {2013},
  doi = {10.1016/j.molliq.2012.12.009}
}

@article{vicsek2012collective,
	title={Collective motion},
	author={Vicsek, Tam{\'a}s and Zafeiris, Anna},
	journal={Physics Reports},
	volume={517},
	number={3-4},
	pages={71--140},
	year={2012},
	publisher={Elsevier}
}

@article{pedley2016spherical,
	title={Spherical squirmers: models for swimming micro-organisms},
	author={Pedley, TJ},
	journal={IMA Journal of Applied Mathematics},
	volume={81},
	number={3},
	pages={488--521},
	year={2016},
	publisher={Oxford University Press}
}

@article{pagonabarraga2013structure,
	title={The structure and rheology of sheared model swimmer suspensions},
	author={Pagonabarraga, Ignacio and Llopis, Isaac},
	journal={Soft Matter},
	volume={9},
	number={29},
	pages={7174--7184},
	year={2013},
	publisher={Royal Society of Chemistry}
}

@book{allen2017computer,
	title={Computer simulation of liquids},
	author={Allen, Michael P and Tildesley, Dominic J},
	year={2017},
	publisher={Oxford University Press}
}

@article{Dey2012,
    title={Spatial Structures and Giant Number Fluctuations in Models of Active Matter},
    author={Dey, Supravat and Das, Dibyendu and Rajesh, R.},
    journal={Physical Review Letters},
    volume={108},
    number={23},
    pages={238001},
    year={2012},
    publisher={American Physical Society},
    doi={10.1103/PhysRevLett.108.238001}
}

@article{Pessot2018,
  author = {Pessot, Giorgio and L{\"o}wen, Hartmut and Menzel, Andreas M.},
  title = {Binary pusher--puller mixtures of active microswimmers and their collective behaviour},
  journal = {Molecular Physics},
  volume = {116}, number = {21--22}, pages = {3401--3408}, year = {2018},
  doi = {10.1080/00268976.2018.1496291}
}

@article{Lighthill1952,
  author = {Lighthill, M. J.},
  title = {On the squirming motion of nearly spherical deformable bodies through liquids at very small {R}eynolds numbers},
  journal = {Communications on Pure and Applied Mathematics},
  volume = {5}, number = {2}, pages = {109--118}, year = {1952},
  doi = {10.1002/cpa.3160050201}
}

@article{Blake1971,
  author = {Blake, J. R.},
  title = {A spherical envelope approach to ciliary propulsion},
  journal = {Journal of Fluid Mechanics},
  volume = {46}, number = {1}, pages = {199--208}, year = {1971},
  doi = {10.1017/S002211207100048X}
}

@article{Ishikawa2006,
  author = {Ishikawa, Takuji and Simmonds, M. P. and Pedley, T. J.},
  title = {Hydrodynamic interaction of two swimming model micro-organisms},
  journal = {Journal of Fluid Mechanics},
  volume = {568}, pages = {119--160}, year = {2006},
  doi = {10.1017/S0022112006002631}
}

@article{Thampi2016,
  author = {Thampi, Sumesh P. and Yeomans, Julia M.},
  title = {Active turbulence in active nematics},
  journal = {The European Physical Journal Special Topics},
  volume = {225}, pages = {651--662}, year = {2016},
  doi = {10.1140/epjst/e2015-50324-3}
}

@article{Giomi2015,
  author = {Giomi, Luca},
  title = {Geometry and topology of turbulence in active nematics},
  journal = {Physical Review X},
  volume = {5}, number = {3}, pages = {031003}, year = {2015},
  doi = {10.1103/PhysRevX.5.031003}
}

@article{Bardfalvy2020,
  author = {B{\'a}rdfalvy, D{\'o}ra and Anjum, Shan and Nardini, Cesare and Morozov, Alexander and Stenhammar, Joakim},
  title = {Symmetric mixtures of pusher and puller microswimmers behave as noninteracting suspensions},
  journal = {Physical Review Letters},
  volume = {125}, number = {1}, pages = {018003}, year = {2020},
  doi = {10.1103/PhysRevLett.125.018003}
}

@article{Palmer2022,
  author = {Palmer, Bryce and Yan, Wen and Gao, Tong},
  title = {Hydrodynamic instabilities of activity-balanced binary suspensions},
  journal = {Physical Review Fluids},
  volume = {7}, number = {6}, pages = {063101}, year = {2022},
  doi = {10.1103/PhysRevFluids.7.063101}
}

@article{Hoell2019,
  author = {Hoell, Christian and L{\"o}wen, Hartmut and Menzel, Andreas M.},
  title = {Multi-species dynamical density functional theory for microswimmers: Derivation, orientational ordering, trapping potentials, and shear cells},
  journal = {The Journal of Chemical Physics},
  volume = {151}, number = {6}, pages = {064902}, year = {2019},
  doi = {10.1063/1.5099554}
}

@article{Ishikawa2008,
  author = {Ishikawa, Takuji and Locsei, J. T. and Pedley, T. J.},
  title = {Development of coherent structures in concentrated suspensions of swimming model micro-organisms},
  journal = {Journal of Fluid Mechanics},
  volume = {615}, pages = {401--431}, year = {2008},
  doi = {10.1017/S0022112008003807}
}

@article{Yoshinaga2017,
  author = {Yoshinaga, Natsuhiko and Liverpool, Tanniemola B.},
  title = {Hydrodynamic interactions in dense active suspensions: From polar order to dynamical clusters},
  journal = {Physical Review E},
  volume = {96}, number = {2}, pages = {020603}, year = {2017},
  doi = {10.1103/PhysRevE.96.020603}
}

@article{Narayan2007,
  author = {Narayan, Vijay and Ramaswamy, Sriram and Menon, Narayanan},
  title = {Long-lived giant number fluctuations in a swarming granular nematic},
  journal = {Science},
  volume = {317}, number = {5834}, pages = {105--108}, year = {2007},
  doi = {10.1126/science.1140414}
}

@article{Zhang2010,
  author = {Zhang, H. P. and Be'er, Avraham and Florin, E.-L. and Swinney, Harry L.},
  title = {Collective motion and density fluctuations in bacterial colonies},
  journal = {Proceedings of the National Academy of Sciences},
  volume = {107}, number = {31}, pages = {13626--13630}, year = {2010},
  doi = {10.1073/pnas.1001651107}
}

@article{Fruchart2021,
  author = {Fruchart, Michel and Hanai, Ryo and Littlewood, Peter B. and Vitelli, Vincenzo},
  title = {Non-reciprocal phase transitions},
  journal = {Nature},
  volume = {592}, pages = {363--369}, year = {2021},
  doi = {10.1038/s41586-021-03375-9}
}

@article{Dinelli2023,
  author = {Dinelli, Alberto and O'Byrne, J{\'e}r{\'e}my and Curatolo, Agnese and Zhao, Yongfeng and Sollich, Peter and Tailleur, Julien},
  title = {Non-reciprocity across scales in active mixtures},
  journal = {Nature Communications},
  volume = {14}, pages = {7035}, year = {2023},
  doi = {10.1038/s41467-023-42713-5}
}

@article{Kreienkamp2024,
  author = {Kreienkamp, Kim L. and Klapp, Sabine H. L.},
  title = {Nonreciprocal alignment induces asymmetric clustering in active mixtures},
  journal = {Physical Review Letters},
  volume = {133}, number = {25}, pages = {258303}, year = {2024},
  doi = {10.1103/PhysRevLett.133.258303}
}

@article{Jose2022,
  author = {Jose, Ajesh and Ariel, Gil and Be'er, Avraham},
  title = {Physical characteristics of mixed-species swarming colonies},
  journal = {Physical Review E},
  volume = {105}, number = {6}, pages = {064404}, year = {2022},
  doi = {10.1103/PhysRevE.105.064404}
}

@article{Natan2022,
  author = {Natan, Gal and Worlitzer, Vasco M. and Ariel, Gil and Be'er, Avraham},
  title = {Mixed-species bacterial swarms show an interplay of mixing and segregation across scales},
  journal = {Scientific Reports},
  volume = {12}, pages = {16500}, year = {2022},
  doi = {10.1038/s41598-022-20644-3}
}

@article{Klindt2015,
  author = {Klindt, Gary S. and Friedrich, Benjamin M.},
  title = {Flagellar swimmers oscillate between pusher- and puller-type swimming},
  journal = {Physical Review E},
  volume = {92}, number = {6}, pages = {063019}, year = {2015},
  doi = {10.1103/PhysRevE.92.063019}
}

@article{Zhang2025,
  author = {Zhang, Minkang and Yu, Zhaosheng and Xia, Yan and Zhu, Chenlin and Lin, Zhaowu and Lu, Wei},
  title = {The collective motion of a binary pusher--puller mixture in viscoelastic fluids},
  journal = {Engineering Applications of Computational Fluid Mechanics},
  volume = {19}, number = {1}, pages = {2547249}, year = {2025},
  doi = {10.1080/19942060.2025.2547249}
}

@phdthesis{LaraChavero2026thesis,
  author = {Lara-Chavero, Z. Z.},
  title  = {Chirality as a Control Parameter in Active Microswimmer Systems},
  school = {Universitat de Barcelona},
  address = {Barcelona, Spain},
  year   = {2026},
  url    = {https://hdl.handle.net/10803/698320}
}

@book{Kruger2017LBbook,
  author    = {Kr{\"u}ger, Timm and Kusumaatmaja, Halim and Kuzmin, Alexandr and Shardt, Orest and Silva, Goncalo and Viggen, Erlend Magnus},
  title     = {The Lattice {B}oltzmann Method: Principles and Practice},
  series    = {Graduate Texts in Physics},
  publisher = {Springer},
  address   = {Cham},
  year      = {2017},
  doi       = {10.1007/978-3-319-44649-3}
}

@article{dHumieres2002,
  author  = {d'Humi{\`e}res, Dominique and Ginzburg, Irina and Krafczyk, Manfred and Lallemand, Pierre and Luo, Li-Shi},
  title   = {Multiple-relaxation-time lattice {B}oltzmann models in three dimensions},
  journal = {Philosophical Transactions of the Royal Society A},
  volume  = {360},
  number  = {1792},
  pages   = {437--451},
  year    = {2002},
  doi     = {10.1098/rsta.2001.0955}
}

@article{Ladd1994a,
  author  = {Ladd, Anthony J. C.},
  title   = {Numerical simulations of particulate suspensions via a discretized {B}oltzmann equation. {P}art 1. {T}heoretical foundation},
  journal = {Journal of Fluid Mechanics},
  volume  = {271},
  pages   = {285--309},
  year    = {1994},
  doi     = {10.1017/S0022112094001771}
}

@article{Llopis2010,
  author  = {Llopis, I. and Pagonabarraga, I.},
  title   = {Hydrodynamic interactions in squirmer motion: Swimming with a neighbour and close to a wall},
  journal = {Journal of Non-Newtonian Fluid Mechanics},
  volume  = {165},
  pages   = {946},
  year    = {2010},
  doi     = {10.1016/j.jnnfm.2010.01.023}
}

\end{document}